\documentclass[twocolumn,trackchanges]{aastex701}
\usepackage{acro}
\acsetup{patch/longtable=false} 
\usepackage{graphicx}	
\usepackage{amsmath, amssymb, graphicx, color, units, xspace}
\usepackage{hyperref}
\usepackage{fontawesome5}
\usepackage{xcolor}
\usepackage[T1]{fontenc}

\graphicspath{ {./} }

\newcommand{\q}{\ensuremath{q}\xspace}

\newcommand{\Msun}{\ensuremath{\,\rm{M}_{\odot}}\xspace}

\newcommand{\Msolar}{$M_\odot$}

\definecolor{nicered}{rgb}{0.7,0.1,0.1}
\definecolor{nicegreen}{rgb}{0.1,0.5,0.1}

\DeclareAcronym{UFD}{
  short = UFD ,
  long  = ultra-faint dwarf
}
\DeclareAcronym{BHNS}{
  short = BHNS ,
  long  = black hole--neutron star
}

\DeclareAcronym{BNS}{
  short = BNS ,
  long  = binary neutron star
}

\DeclareAcronym{BBH}{
  short = BBH ,
  long  = binary black hole
}

\DeclareAcronym{NS}{
  short = NS ,
  long  = neutron star
}

\DeclareAcronym{BH}{
  short = BH ,
  long  = black hole
}

\DeclareAcronym{LVK}{
  short = LVK ,
  long  = LIGO-Virgo-KAGRA
}

\DeclareAcronym{GW}{
  short = GW ,
  long  = gravitational wave
}

\DeclareAcronym{CE}{
  short = CE ,
  long  = common-envelope
}

\DeclareAcronym{SMT}{
  short = SMT ,
  long  = stable mass transfer
}

\DeclareAcronym{DCO}{
  short = DCO ,
  long  = double-compact object
}

\DeclareAcronym{ZAMS}{
  short = ZAMS ,
  long  = zero-age main sequence
}

\DeclareAcronym{MRR}{
  short = MRR ,
  long  = mass ratio reversal
}

\begin{document}

\title{Self-Interacting Dark Matter in the First Billion Years}

\author[orcid=0000-0002-1732-8040,sname='Smith']{Tyler B. Smith}
\affiliation{Department of Physics and Astronomy
University of Southern California, CA 90089, USA}
\affiliation{Department of Physics and Astronomy
University of California, Irvine, CA 92697, USA}
\email[show]{tylerbs@uci.edu}  

\author[orcid=0000-0002-0378-5195,gname='Michael',sname='Ryan']{Michael Ryan}
\affiliation{Center for Particle Cosmology, Department of Physics and Astronomy, University of Pennsylvania, Philadelphia, PA, 19104, USA}
\email[]{mryan1@sas.upenn.edu}

\author[orcid=0000-0002-4965-0907,sname='Silverman']{Maya Silverman}
\affiliation{DARK, Niels Bohr Institute, University of Copenhagen, Copenhagen 2200, Denmark}
\email[]{maya.silverman@nbi.ku.dk}  

\author[orcid=0000-0001-8555-0164,sname='Kaplinghat']{Manoj Kaplinghat}
\affiliation{Department of Physics and Astronomy
University of California, Irvine, CA 92697, USA}
\email[]{mkapling@uci.edu}

\begin{abstract}
We present a suite of dark-matter-only cosmological $N$-body simulations studying the effects of dark matter self-interactions in the first billion years of the Universe's history. We simulate Cold Dark Matter (CDM) and two Self-Interacting Dark Matter (SIDM) cosmologies, one with a constant cross section of $70$~cm$^2$/g and one with a velocity-dependent cross section with $\sigma_0 = 147$~cm$^2$/g and $w = 24$~km/s. Large scale structure is largely consistent across the three models, with the halo mass functions agreeing within $10\%$. Self-interactions instead primarily impact halo internal structure and substructure, as early as $z \approx 15$. SIDM halos are systematically rounder and develop isothermal cores, and the subhalo abundance is depleted compared to CDM for halos with masses in the range of $10^9$--$10^{10}$~\Msun. Studying the gravothermal evolution of our halos, we find none that have begun to core collapse by $z=6$, even though analytic estimates flag up to roughly 10\% of our best-resolved halos ($>10^5$ particles) as collapse candidates. The rapid, merger-dominated assembly of early halos is likely slowing down the gravothermal evolution in these halos, and our results indicate that the fraction of well-resolved halos that 
are deep in the collapse phase by $z=6$ is $\lesssim1\%$ in the absence of baryons. These results show that self-interactions reshape halo structure well before reionization, early enough to influence star formation in the first galaxies, and motivate the high-redshift Universe as a complementary probe of the SIDM cross section.

\end{abstract}


\section{Introduction}
\label{sec:intro}
Self-interacting dark matter (SIDM;~\citealt{Spergel:1999mh}) is an alternative to the collisionless cold dark matter (CDM) paradigm that retains the success of CDM on large-scale structure \citep[e.g.,][]{Springel:2006-review,Frenk:2012} while potentially alleviating small-scale tensions \citep[for reviews, see][]{Tulin:2017ara,adhikari:2025-review}. The study of SIDM has largely been focused on low-redshift probes such as the Milky Way and its satellites \citep{Zavala:2013,Read:2018,Robles:2019,Kaplinghat:2019,Nadler:2020,Nishikawa:2020,Correa:2021,Fischer:2026, mezghanni_baryon-accelerated_2026}, dwarf galaxies \citep{Rocha:2013,Kaplinghat:2016,Silverman:2023,Roberts:2025-pheno}, galactic rotation curves \citep{Kuzio:2010,Creasey:2017,Ren:2019,Roberts:2025-curves,Jia:2026}, galaxy clusters \citep{Peter:2013,Robertson:2019clusters,Bhattacharyya22}, stellar streams \citep{Zhang:2025,Hainje:2025}, strong lensing perturbers \citep{Nadler:2023nrd,Tajalli:2025,Li:2025,Kong:2026,Gilman:2026}, and recently gravitational wave lensing \citep{vujeva2026}. A notable exception is \citet{Kurmus:2022}, who focused on the power-spectrum cutoff induced by dark-radiation coupling in their simulations to $z=6.5$, finding that the inclusion of self-interactions had a negligible effect by comparison.

Such high-redshift studies are increasingly timely: the James Webb Space Telescope~(JWST) is now probing galaxies deep into the epoch of reionization, while the recently launched Nancy Grace Roman Space Telescope will soon extend these searches to the rarest, most massive systems over wide areas. JWST has already identified a large sample of galaxies at these epochs \citep{Naidu2022b, Castellano_2022, Finkelstein2022ApJ, Harikane2023mar, mcleodjan24, Donnansep24, Conselice:2025, Whitler:2025, Castellano:2025vkt, Perez-Gonzalez:2025bqr,Weibel:2026}, including a growing number of spectroscopically confirmed systems at $z_{\rm spec}>10$ \citep{Robertson:2023,curtis-lakemay23, Wang2023apj, Harikaneapj2024, Carniani_2024,Harikane:2025,Napolitano_2025,Naidu:2026,Donnan:2026}. Several of these galaxies exhibit extreme properties: stellar masses $\gtrsim10^{10}\,M_\odot$ within the first $\sim500$--700~Myr~\citep{labbe2023, Xiao2024Nat}, unusually high star-formation efficiencies ($>5$--$10\%$; \citealt{Boylan-Kolchin:2023,Harikaneapj2024, Perez-Gonzalez:2025bqr, Xiao2024Nat}), and sizes or luminosities unexpected at such early times 
\citep{Wang2023apj,Carniani_2024,Naidu:2026,Donnan:2026}~(but see \citet{yung2025,Krishnan:2025}). 

Furthermore, JWST has uncovered a population of compact (effective radii of $\sim100$~pc), red sources known as ``little red dots'' (LRDs) at $z\gtrsim4$ \citep{Matthee:2024-lrd,Kocevski:2023,Kokorev:2024}. Many show broad Balmer emission lines, indicating accreting supermassive black holes (SMBHs) that appear overly massive relative to their host stellar masses \citep{Harikane:2023,Greene:2024,Hviding:2025}. If these LRDs host SMBHs, they require a seeding mechanism at early times. 

A proposed mechanism to seed SMBHs in LRDs is gravothermal collapse~\citep{lynden-bell:1968,Balberg:2002ue} of SIDM halos~\citep{Jiang:2025jtr,Feng:2025rzf,Roberts:2025poo}. DM self-interactions thermalize the inner halo, first creating an expanding isothermal core, and then continued interactions reverse the process leading to a core with increasing density and decreasing radius. The end state of this process may be the formation of SMBH seeds~\citep{Balberg:2002ue, pollack_supermassive_2015, Feng:2021, gad-nasr_late-time_2023, Jiang:2025jtr}.

Analytic models predict that, for isolated halos, the time to collapse can fall well below the age of the Universe~\citep{Balberg:2002ue, Essig:2019,Outmezguine:2022bhq}. 
The density of halos within the virial radius grows as $(1+z)^3$, and at $z=6$ the virial density of $\sim 2.4\times10^6\,M_\odot/{\rm kpc}^3 ((1+z)/7)^3$ corresponds to a scattering timescale of $\sim 0.4\,{\rm Gyr}$ for $\sigma/m=50\,{\rm cm^2/g}$ at a relative velocity of $100\,{\rm km/s}$. This is already shorter than the age of
the Universe ($\sim 1\,{\rm Gyr}$), and the scattering
timescale is considerably shorter in the denser inner halo. We will explore later in this paper whether this is enough for some halos to be in the core collapse phase. A few points are already worth noting at the outset. As the scattering time scale gets small at high $z$, the halos will also get into the short-mean-free-path regime at which point scatterings inhibit conduction and delay core collapse~\cite{gad-nasr_late-time_2023,gurian_gravothermal_2026,vandenbosch:2026-nsf}. Additionally, the conduction-driven evolution is counteracted by the impact of mergers~\cite{Raut:2026asu}. We also know that self-interactions speed up subhalo disruption and delay gravothermal collapse in some halos~\citep{Silverman:2026}. 

In this paper, we present cosmological N-body simulations of SIDM with both constant and velocity-dependent cross sections, across multiple box sizes and resolutions, aimed at studying the evolution of $10^{7-11}$~\Msolar{} halos in the first billion years of the Universe's history ($z \gtrsim 6$). We study the effects of self interactions on halo abundances, halo shapes, subhalo disruption, and gravothermal collapse. We find that halo abundances are essentially unchanged, while differences in halo shapes and in subhalo abundances are present as early as $z\approx15$, with the suppression of subhalos growing with host mass.
We place an upper limit on the gas that the additional subhalos disrupted in SIDM could deliver to their hosts, and discuss whether early star formation could be altered.
Finally, we explore whether our halos, which are hierarchically assembled through ongoing mergers and accretion, undergo gravothermal collapse within the first billion years of the Universe's evolution. 

We describe our simulations, together with the analytic collapse prescription we compare against, in Section~\ref{sec:methods}, and present our results on the halo mass function, halo shapes, subhalo survival and merger histories, gas inflow from disrupted subhalos, and gravothermal collapse, together with their implications for star formation and LRDs, in Section~\ref{sec:results}. We summarize our conclusions in Section~\ref{sec:conclusions}.
\citep{Jiang:2025jtr,Feng:2025rzf,Roberts:2025poo}.

\section{Methodology}
\label{sec:methods}
\subsection{Simulations}
\label{subsec:sims}

We perform several cosmological simulations using the publicly available \texttt{GIZMO} code \citep{Hopkins:2014qka} with initial conditions made using Multi-Scale Initial Conditions (\texttt{MUSIC}) \citep{Hahn_2011} where we assume a flat $\Lambda$CDM cosmology, with parameters $\Omega_m = 0.315$, $\Omega_\Lambda = 0.685$, and $h =0.674$ \citep{Aghanim:2020}. We analyze two simulation volumes: a \texttt{BigBox (BB)} with comoving side length $L = 35$ Mpc/h and a \texttt{LittleBox (LB)} with $L=7$ Mpc/h. These runs are designed to probe complementary regimes: the larger box captures rare, massive halos, while the smaller box provides higher mass resolution for analyzing small-scale structure. 
\texttt{BigBox} and \texttt{LittleBox} are simulated for $1024^3$ particles with a DM particle mass of $m_{\rm \scriptscriptstyle DM} = 3.5 \times 10^6 \, \rm M_\odot/h$ and $2.8 \times 10^4\, \rm M_\odot/h$, respectively. 

All simulations are initialized at $z = 99$. Both volumes use a gravitational softening length of $\epsilon = 0.2$/h comoving kpc, held fixed in comoving coordinates until it reaches a maximum physical value of $0.02$/h kpc ($\approx 30$ pc) at $z = 9$, after which it is constant in physical units; the physical softening therefore never exceeds $\approx 30$ pc. Dark matter self-interactions are modeled with the Monte Carlo scattering module in \texttt{GIZMO} \citep{Rocha:2013, Robles:2017}, in which each pair of neighboring particles scatters with a probability set by the cross section, their relative velocity, the timestep, and the overlap of their smoothing kernels. Scatterings are elastic and isotropic in the pair's center-of-mass frame, conserving energy and momentum. For the velocity-dependent model we use the viscosity cross section $\sigma_V(v)$ of \citet{Yang:2022hkm}:

\begin{equation}
    \sigma_{\scriptscriptstyle V}(v) = \frac{6\sigma_0 w^6}{v^6}\left[\left(2+\frac{v^2}{w^2}\right)\ln\left(1+\frac{v^2}{w^2}\right) - \frac{2v^2}{w^2}\right] \, .
\end{equation}

Each box was simulated for a CDM case as well as two SIDM models: one with a constant cross section of $\sigma_0=$ 70~cm$^2$/g,
and another with a velocity-dependent cross section with $\sigma_0 = 147$~cm$^2$/g and the characteristic velocity $w = 24$~km/s \citep{Yang:2022mxl,Nadler:2023nrd}. The characteristic velocity, $w$, is defined as the ratio of the model's mediator mass, $m_\phi$, to the dark matter mass, $m_\chi$, i.e. $w\equiv m_\phi c/m_\chi$. We use the shorthand s70v0 for the constant cross section and s147v24 for the velocity dependent cross section throughout. For reference, the effective cross section (see Eq. 4.2 in \citet{Yang:2022hkm}) $\langle\sigma_{\scriptscriptstyle V}\rangle\simeq 9.7$, 0.79, and $0.085~\rm cm^2/g$ at $v=20$, 50, and $100~\rm km/s$, and it exceeds $70~\rm cm^2/g$ only for $v\lesssim 6~\rm km/s$; this model therefore has a smaller effective cross section than the constant cross section model in all but our lowest-mass halos.

We adopt a timestep accuracy parameter $\kappa = 0.002$, two orders of magnitude below the \textsc{GIZMO} default, following \citet{Palubski:2024}, who show that this value is sufficient to prevent spurious cooling during a halo's collapse. We also set the gravitational softening tolerance parameter to $\eta = \kappa = 0.002$, as recommended.

Snapshots are saved at every integer redshift from $z=16$ to $z=6$ (and at $z=20$ and 18 before that). Dark matter halos are identified using the \texttt{Rockstar} halo finder \citep{Behroozi_2012a} and merger trees are constructed with \texttt{Consistent Trees} \citep{Behroozi_2012b}. To minimize noise and ensure robust statistics we place a resolution cut of $> 200$ particles per halo, unless otherwise stated. This threshold yields a smooth transition between the low-mass limit of the \texttt{BB} and the high-mass end of the \texttt{LB}, ensuring completeness across the halo mass function.

\begin{figure*}[ht!]
    \centering
    \includegraphics[width=0.7\linewidth]{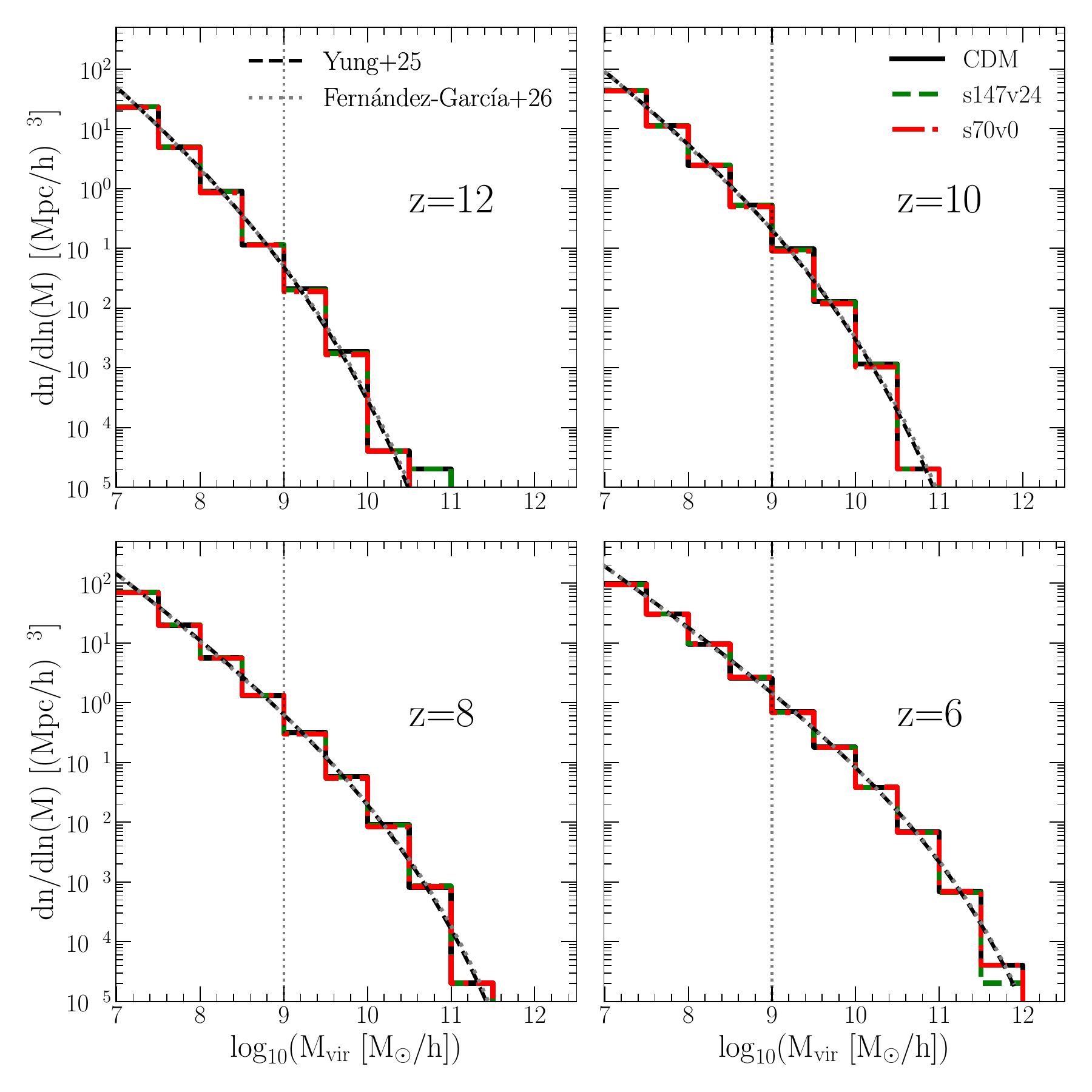}
    \caption{Halo mass functions, $dn/d\ln M$ per comoving volume, from the \texttt{BigBox (BB)} and \texttt{LittleBox (LB)} simulations at $z=12$, 10, 8, and 6. The grey vertical line marks our adopted transition mass of $M_{\rm vir} = 10^9 \, \rm M_\odot/h $, above which we use \texttt{BB} and below which we use \texttt{LB}. Analytic fits from \citet{yung2025} (dashed-black line) and \citet{fernandezgarcia2025hmf} (dotted-black line) are included. Our CDM (black) and SIDM models with constant ($\sigma/m = 70 \,\mathrm{cm^2/g}$; red) and velocity-dependent ($\sigma/m = 147 \,\mathrm{cm^2/g}, w=24\,\mathrm{km/s}$; green) cross sections yield nearly indistinguishable halo abundances across all redshifts shown.}
    \label{fig:hmf}
\end{figure*}

\subsection{Analytic prescription for gravothermal collapse}
\label{sec:analytic_collapse}
The timescale of gravothermal collapse for an isolated halo can be calculated from the gravothermal fluid equations \citep{Balberg:2002ue, Essig:2019, Nishikawa:2020}, which give $t_{\mathrm{coll}} \simeq 400\,t_{c,0}$ \citep{Outmezguine:2022bhq}, consistent with the collapse times found by \citet{vandenbosch:2026-nsf}. Here the collisional timescale $t_{c,0}$ is
\begin{equation}
    t_{c,0} = \frac{2}{3\,\alpha\,C} 
    \left(\sigma_0\,\rho_{c,0}\,v_{c,0}\right)^{-1} \,,
    \label{eq:tc0}
\end{equation}
and $C$ is an order-one numerical constant fit to simulations. We are not able to fit for $C$ from these simulations because, as we discuss in Section~\ref{sec:gravothermal-collapse}, halos do not reach gravothermal collapse. We take $C = 0.6$, on the conservative end of the values used in the literature~\citep{Essig:2019, Outmezguine:2022bhq, Nishikawa:2020, Palubski:2024, koda_gravothermal_2011, Yang_2023}. In Section~\ref{sec:gravothermal-collapse}, we discuss how our results are impacted by varying $C$. The core density, $\rho_{c,0}$, and core velocity dispersion, $v_{c,0}$, are typically evaluated at the onset of gravothermal collapse, 
and these can be connected to the NFW profile of the halo in the absence of collisions as $\rho_{c,0} = 2.4\,\rho_s$ and $v_{c,0} = 0.64\,V_{\rm max}$~\citep{Outmezguine:2022bhq} where $\rho_s$ is the NFW scale density and $V_{\rm max}$ is the maximum circular velocity. We compute both of these values by fitting an NFW profile in \texttt{Colossus} \citep{Diemer2018colossus} to our simulated CDM halos using their virial mass ($M_{\rm vir}$) and virial concentration ($c_{\rm vir} = r_{\rm vir}/r_{\rm s}$), documented in the merger trees, as input. 

The equation above for collapse time only applies when the halo is in the long-mean-free-path regime or close to it when the collapse phase begins. Recently, \citet{gurian_gravothermal_2026} derived a more general formula. For the models simulated here, however, 
using Eq.~\ref{eq:tc0} should be a good approximation since the halos don't reach deep into the short-mean-free-path regime. 
Two further assumptions should be kept in mind. The collapse time described above was validated for isolated halos of fixed mass, whereas we evaluate it with each halo's NFW parameters at $z=6$. Comparing $t_{\rm coll}$ with the age of the Universe at $z=6$ overestimates the time available for collapse, since our halos assemble most of their mass over the few hundred Myr preceding $z=6$. We quantify this using each halo's formation time in Section~\ref{sec:gravothermal-collapse}. We discuss this further later.

\section{Results}
\label{sec:results}

\subsection{Halo Mass Function}
\label{sec:hmf}
Early-Universe observations offer a new window onto dark matter physics, so we first ask how SIDM changes the basic census of halos, starting with the halo mass functions (HMFs) measured from both our \texttt{BigBox} and \texttt{LittleBox} in Figure~\ref{fig:hmf}. Results are given at four redshifts, $z=12$, 10, 8, and 6. We count only distinct host halos; subhalos are treated in Section~\ref{sec:subhalo-survival}. The vertical line marks a conservative mass threshold of $M_{\rm vir} = 10^9 \, \rm M_\odot/h$, above which the histograms correspond to the \texttt{BigBox} and below they correspond to the \texttt{LittleBox}. We show the HMFs in this way to maintain consistent resolution and minimize noise.

For comparison, we include analytic fits from \citet{yung2025} and \citet{fernandezgarcia2025hmf}, as implemented in \texttt{Colossus} \citep{Diemer2018colossus}; both are calibrated to high redshifts ($z\sim 20)$ and are thus well-suited for comparison with our simulation suite. In all bins containing at least 100 halos, our simulated HMFs agree with both analytic fits to within $\sim15\%$, which is comparable to the difference between the two fits themselves ($\sim10\%$), showing our simulations produce populations consistent with these studies.

The CDM and SIDM HMFs are nearly identical across our models,  with the SIDM-to-CDM ratio, in the same bins, within $\lesssim5\%$ of unity for the velocity-dependent model and within $\lesssim10\%$ for the constant cross section model. This agrees with previous SIDM simulations at lower redshift, which find the large-scale clustering and the abundance of isolated halos to be unchanged relative to CDM \citep{Rocha:2013, Nadler:2023nrd}. Prior to the collapse of density perturbations into halos, the densities are too low for self-interactions in our simulated models to matter, so SIDM and CDM start from, and follow, the same perturbations \citep{Dave:2000ar, Rocha:2013}; i.e. our models can share the same ICs. Once halos have formed, scattering acts to redistribute energy inside them, rather than to change the number density of halos. Even so, it is notable that the agreement holds for the large cross sections and early times presented here. 

The small residual offset reflects a systematic shift in halo masses rather than a change in the number of halos. Matching halos between the CDM and SIDM runs by position (each CDM host is paired with the nearest SIDM host within $0.2R_{\rm vir}$), we find that SIDM halos have slightly lower virial masses. This difference is $\lesssim2\%$ for the velocity-dependent model and $\lesssim5\%$ for the constant cross section, with the largest shifts at $z=12$ ($\sim3\%$ by $z=6$), while $V_{\rm max}$ changes by $\lesssim2\%$. A mass shift of this size accounts for most of the $\sim10\%$ difference in abundance at fixed mass. The halo abundances that underpin predictions for the UV luminosity function and stellar mass function of high-redshift galaxies are therefore essentially unchanged by SIDM. We discuss in the following section SIDM signatures which appear in the halo internal structure and substructure. 

\subsection{Halo Shapes}
\begin{figure}
    \centering
    \includegraphics[width=0.85\linewidth]{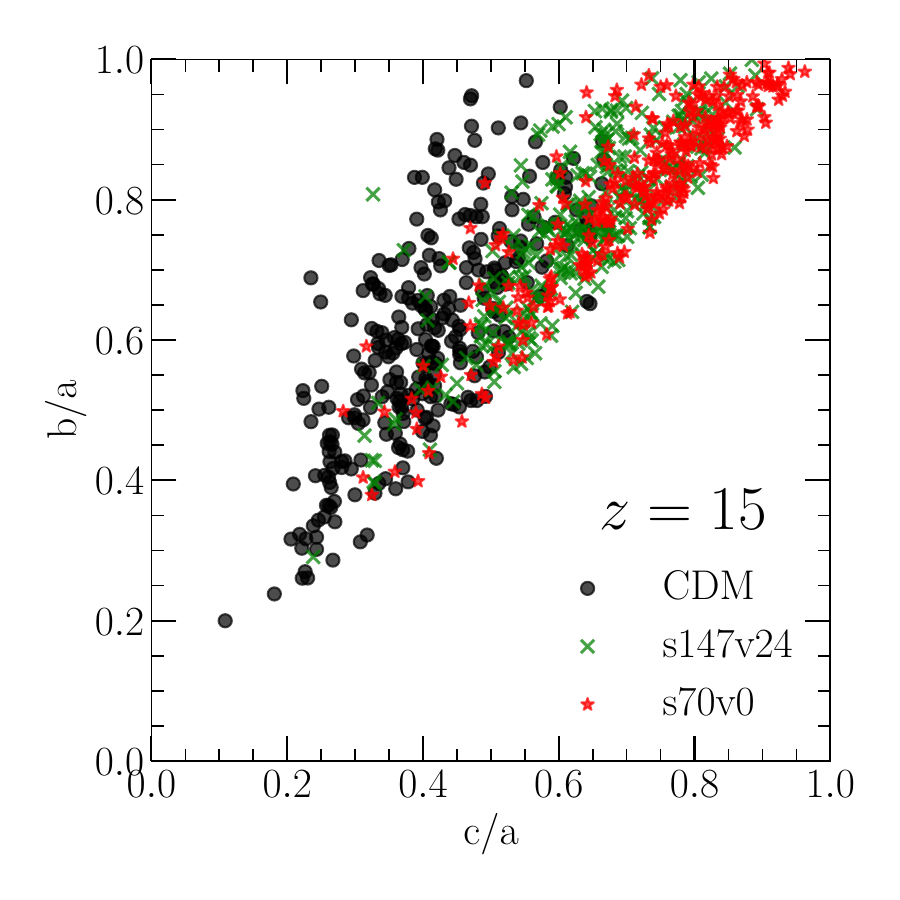}
    \includegraphics[width=0.85\linewidth]{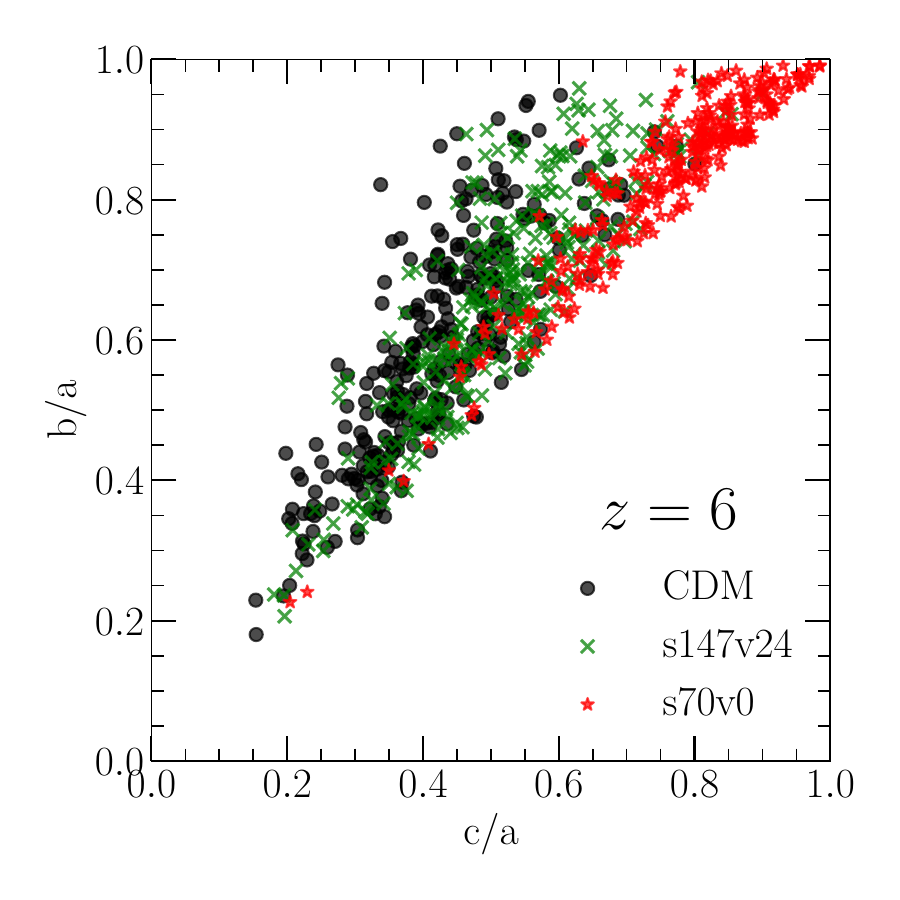}
    \caption{Halo shapes in the \texttt{LittleBox} simulations for the 300 most massive host halos in each model at $z=15$ (top) and $z=6$ (bottom). Each point shows the intermediate-to-major ($b/a$) versus minor-to-major ($c/a$) axis ratio. Black circles correspond to CDM halos, green crosses to the velocity-dependent SIDM model with $w= 24\,\mathrm{km/s}$, and red stars to the constant cross section model with $\sigma_0 = 70\,\mathrm{cm^2/g}$. SIDM halos are systematically rounder than their CDM counterparts at both redshifts, reflecting how self-interactions isotropize the particle velocities.}
    \label{fig:shapes}
\end{figure}

While the total abundance of halos as a function of mass is consistent across CDM and SIDM models, we will show that self interactions leave clear imprints on a halo's internal structure. We begin this discussion by analyzing the overall shape of halos. Figure~\ref{fig:shapes} shows the 
axes ratios for the 300 most massive host halos in each model of the \texttt{LittleBox} run at $z=15$ ($M_{\rm vir} \gtrsim 3.8\times10^7\, \rm M_\odot/h $) and $z=6$ ($M_{\rm vir} \gtrsim 1.2\times10^9\, \rm M_\odot/h $). We select the most massive hosts because they are the best resolved, which limits noise in the measured axis ratios, and 300 halos per model keeps the figure legible; the ordering of the median axis ratios is unchanged if we instead select the 100 most massive hosts or all distinct halos with at least $10^3$ particles. Halo shapes are characterized by the principal axes of the best-fit ellipsoid to the bound particles within $R_{\rm vir}$, $a \geq b \geq c$, computed following \citet{Zemp:2011} in \texttt{Rockstar}. In the plane, $b/a$ vs $c/a$, spherical halos live in the upper right, $\sim (1,1)$, whereas more elongated or triaxial systems lie toward the lower left.

At both redshifts, the CDM sample (black points) spans a wide range of axis ratios, reflecting the triaxial nature of collisionless structure formation \citep{Dubinski91}, while increasing the effective cross section (CDM $\rightarrow$ s147v24 $\rightarrow$ s70v0) leads to higher sphericity, with the constant cross section model exhibiting clustering at $c/a \gtrsim 0.8$. This separation between CDM and the SIDM models is already apparent at $z = 15$ and persists to $z =6$, indicating that self-interactions isotropize halo shapes within the first few hundred Myr of assembly and maintain this signature throughout the redshift range probed here. This is expected; for $\sigma/m=70~\rm cm^2/g$, the scattering time at the mean density within the virial radius, $(\rho \, v \, \sigma/m)^{-1}$, with $v$ the mean relative velocity between particle pairs, is $\sim0.1$~Gyr or shorter for the $z=15$ halos in Figure~\ref{fig:shapes}. This is shorter than the age of the Universe at that redshift ($\approx0.27$~Gyr), and it is considerably shorter in the denser inner halo. While the abundance of halos is comparable between DM models, the halo shapes could provide a clear discriminator between our models, but this needs to be checked in simulations with baryons.

A potential observational handle comes from the observed fraction of disks and bulges, with current observations extending to $z\approx3$ \citep{Benton:2024,vanAsselt:2026} and higher redshift observations within JWST's grasp \citep{Tang:2025}. The relationship of disc/bulge fraction with DM host halo shape was explored in \citet{Liang:2025} who found that rounder halos produced a higher disk fraction, but lower bulge fraction. A measurement of either fraction would help constrain early halo shapes and thus the viability of a given DM model.

We note that the inclusion of baryons tends to sphericalize halos compared to DMO simulations \citep{Chua:2022}, which would reduce the contrast between CDM and SIDM seen in Figure~\ref{fig:shapes}. In hydrodynamic simulations of Milky Way mass galaxies, \citet{Vargya:2022} find much smaller CDM--SIDM shape differences than in DMO runs, with CDM+baryons even producing rounder inner halos ($r\lesssim10$~kpc) than SIDM+baryons. In dwarf galaxies, stellar shapes closely trace the underlying DM halo shape, and both are insensitive to the choice of supernova feedback implementation \citep{Keith:2025}, suggesting that halo shapes can serve as an observable probe of DM physics that is robust to uncertainties in the baryonic modeling. Recent results from AIDA-TNG have shown that self-interactions tend to sphericalize halos to a greater degree than CDM even when baryons are included \citep{Giocoli:2026}. Work by \citet{Pascale:2023}, which analyzes halo shapes within the first 0.9 Gyr of the Universe's history, shows that the effects of baryons are largest in the inner regions and occur at later times (approaching $z\sim 6$); intuitively this makes sense as stars form in the central regions of galaxies and at later times have had more time to affect the halo shape via baryonic processes. Future runs with the inclusion of baryons, and at the cross sections probed here, will test if these results extend to halos in the early Universe for our models. 

\begin{figure}[h!]
    \centering
    \includegraphics[width=0.9\linewidth]{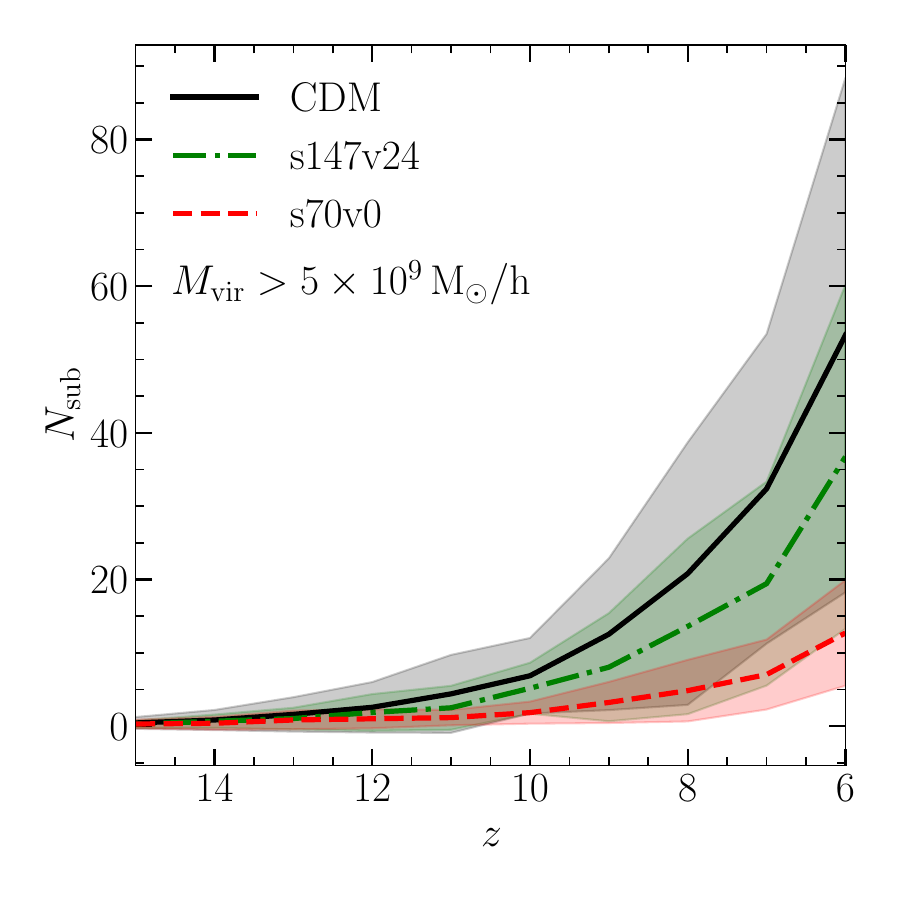}
    \includegraphics[width=0.9\linewidth]{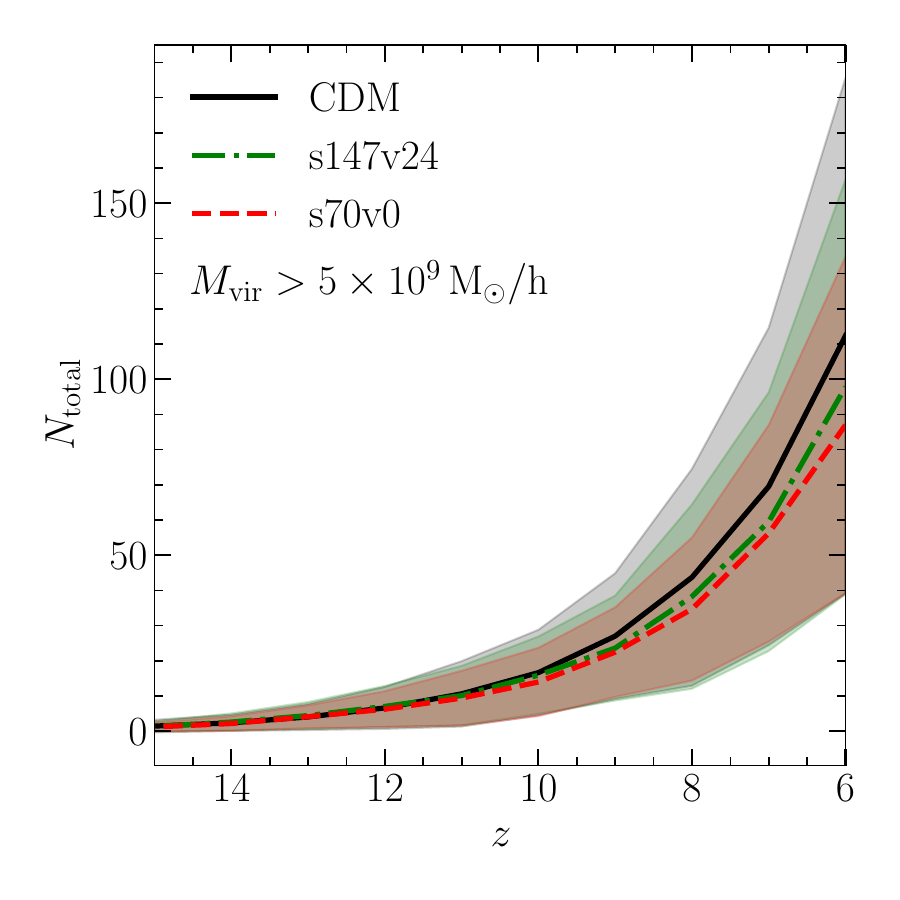}
    \caption{Redshift evolution of $N_\mathrm{sub}$ (top) and $N_\mathrm{total}$ (bottom) along the main progenitor branch of host halos with $M_\mathrm{vir} > 5 \times 10^9\, \rm M_\odot /h$ at $z=6$, for CDM (black),  $\sigma/m=147\,\mathrm{cm^2/g}$, $w=24\,\mathrm{km\,s^{-1}}$ (green), and $\sigma/m = 70\,\mathrm{cm^2/g}$ (red). Solid lines show the mean across all hosts in the sample and shaded bands indicate the $1\sigma$ scatter. $N_\mathrm{sub}$ counts the number of surviving bound subhalos at each snapshot, while $N_\mathrm{total} = N_\mathrm{sub} + N_\mathrm{mergers}$ additionally includes all resolved objects accreted along the main branch.} 
    \label{fig:nsub-vs-z}
\end{figure}

\subsection{Subhalo Survival and Merger Histories}
\label{sec:subhalo-survival}

\begin{figure}[t]
    \centering
    \includegraphics[width=0.9\linewidth]{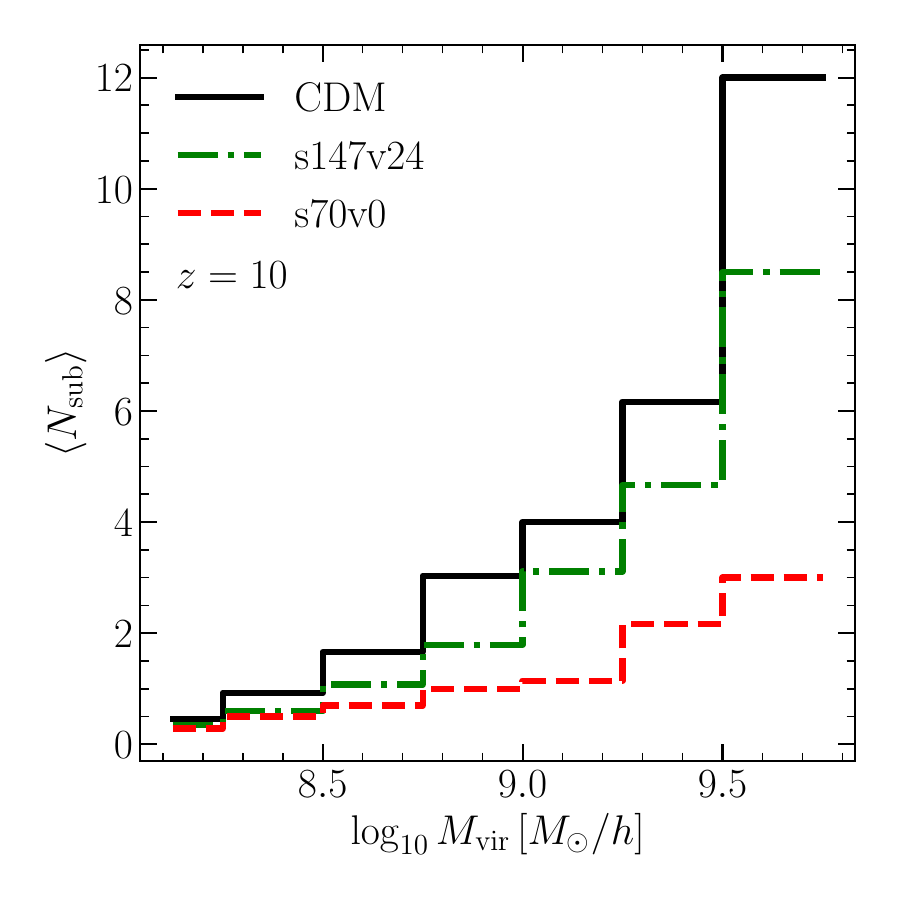}
    \caption{Average number of surviving subhalos per host at $z=10$, $\langle N_\mathrm{sub}\rangle$, as a function of host mass for CDM (black, solid), $\sigma/m = 70\,\mathrm{cm^2/g}$ (red, dashed), and $\sigma/m=147\,\mathrm{cm^2/g}$, $w=24\,\mathrm{km/s}$ (green, dot-dashed). The suppression of surviving subhalos in SIDM relative to CDM grows with host mass: CDM hosts have $\sim$1.6 times as many subhalos as $\sigma/m=70\,\mathrm{cm^2/g}$ hosts in the lowest-mass bin and $\sim$4 times as many in the highest-mass bin, where the velocity-dependent model is suppressed by $\sim$30\%.}
    \label{fig:nsub-vs-mass}
\end{figure}

The same scattering that isotropizes host halos also governs the fate of their subhalos, and it is at the subhalo scale that the effect is largest. CDM's efficient hierarchical assembly produces an abundance of surviving subhalos \citep{Kauffman93}; SIDM reduces this population \citep{Bhattacharyya22}, and we find the suppression is already substantial within the first billion years (Figures~\ref{fig:nsub-vs-z} and~\ref{fig:nsub-vs-mass}).

We define $N_\mathrm{sub}$ as the number of gravitationally bound subhalos identified within a host halo at a given redshift, and $N_\mathrm{total}$ as the cumulative number of objects that have either merged into or currently reside within the host halo over its history. That is, $N_\mathrm{total} = N_\mathrm{sub} + N_\mathrm{mergers}$, where $N_\mathrm{mergers}$ counts all resolved progenitors accreted along the main branch (the halo's single most massive progenitor at each prior snapshot, traced back through cosmic time). 

Figure~\ref{fig:nsub-vs-z} shows the evolution of $N_\mathrm{sub}$ and $N_\mathrm{total}$ of host halos with $M_\mathrm{vir} > 5 \times 10^9\, \rm M_\odot/h$ at $z=6$, a threshold chosen to ensure each host has a sufficient number of resolved subhalos for $N_\mathrm{sub}$ as to not be dominated by noise. Colored lines show the mean across hosts and shaded bands indicate the $1\sigma$ scatter. Differences in $N_\mathrm{sub}$ between CDM and SIDM are visible by $z\sim12$ and grow progressively toward lower redshift, demonstrating that the suppression of substructure is not a sudden late-time effect but rather the cumulative result of enhanced disruption acting over an extended period of cosmic time. 
This growth along the main branch should be interpreted with care, because
the hosts themselves grow: suppression is stronger in more massive hosts at
every redshift (Figure~\ref{fig:nsub-vs-mass}), and at fixed host mass it does
not increase with time (Appendix~\ref{app:nsub-mass}). The widening gap in
Figure~\ref{fig:nsub-vs-z} is therefore driven largely by the growth in host
mass.
In contrast, $N_\mathrm{total}$ remains consistent across all models at all redshifts, confirming that host halos in all models experience comparable large-scale accretion histories. This highlights that self-interactions predominantly enhance the disruption of subhalos after infall, rather than the rate they are accreted.

The subhalo suppression is strongly dependent on host halo mass, and we show in
Figure~\ref{fig:nsub-vs-mass} this relationship for representative redshift, $z=10$ (the same plot at other redshifts is shown in Appendix~\ref{app:nsub-mass}). The factor of $\sim3$ between CDM and s70v0 seen in Figure~\ref{fig:nsub-vs-z} at $z=10$ is averaged over mass, when we bin by mass at a fixed redshift ($z=10$), CDM hosts have only $\sim1.6$ times as many subhalos as s70v0 hosts in the lowest-mass bin, but $\sim4$ times as many in the highest-mass bin, while the velocity-dependent model (s147v24) is suppressed by $\sim30\%$ there. Larger effective cross sections therefore produce fewer surviving subhalos at fixed host mass, and the effect is largest in the most massive hosts. The host-mass dependence is already apparent at $z=15$ (not shown), where CDM hosts in the highest-mass bin have $\sim$3 times as many subhalos as s70v0 hosts. This is consistent with enhanced post-infall disruption through two channels. Scattering within a subhalo drives it toward a cored, less dense configuration that is easier to strip tidally \citep{Dave:2000ar}, and scattering between subhalo and host particles, at relative velocities comparable to the orbital velocity in the host, ejects mass from the subhalo adding to the tidal mass loss \citep[][]{Nadler:2020,Zeng:2022,Klemmer:2026ivv}. This mass loss rate scales as $\rho_{\rm host}\,v\,\sigma(v)/m$, so for a constant cross section it increases with host mass, whereas for s147v24 the cross section falls steeply at the orbital velocities of our more massive hosts, which naturally explains the weaker suppression in that model. Additionally subhalos are decelerated due to the subhalo-halo self-interactions (SSHI)~\cite{Klemmer:2026ivv}, which can change their orbits and bring them closer to the center of the host. 

It is important to note here that subhalos that reach radii $\lesssim1~\rm kpc$ are moving through densities that put the SSHI process in the small-mean-free-path regime or close to it. 
We can ascertain this by considering the probability of subhalo-halo particle scatterings over a length scale $L$ and density $\rho$, which can be written as $\tau = 1 \ (L/{\rm kpc}) (\rho/{10^8~\rm M_\odot kpc^{-3}}) ((\sigma/m)/(50\ \rm cm^2/g))$. The reference density used above $10^8~\rm M_\odot kpc^{-3}$ is typical for cored halos. We can estimate the core densities and core radii as $\rho_{\rm core}\sim2 \rho_s$ and $r_{\rm core}=0.4 r_s$~\cite{Outmezguine:2022bhq}, which works out to, 
\begin{align}
\rho_{\rm core} &\simeq
1.3\times10^8\,M_\odot\,{\rm kpc}^{-3}
\left(\frac{c_{\rm vir}}{4}\right)^{2.3}
\left(\frac{1+z}{7}\right)^3,
\\
r_{\rm core} &\simeq
1.0 \,{\rm kpc}
\left(\frac{M_{\rm vir}}{10^{10}M_\odot}\right)^{1/3}
\left(\frac{c_{\rm vir}}{4}\right)^{-1}
\left(\frac{1+z}{7}\right)^{-1}.
\end{align}
These core densities are consistent with the values we measure for the halos in our simulations (see Figure~\ref{fig:densityprofile}). Plugging in the above estimates for core density and $L=r_{\rm core}$, we see that 
\begin{align} \label{eq:smfp-core}
\tau_{\rm core} &\equiv
\rho_{\rm core}r_{\rm core}\frac{\sigma}{m}
\simeq 1.3
\left(\frac{M_{\rm vir}}{10^{10}M_\odot}\right)^{1/3}
\left(\frac{c_{\rm vir}}{4}\right)^{1.3}
\nonumber\\
&\quad\times
\left(\frac{1+z}{7}\right)^2
\left(\frac{\sigma/m}{50\,{\rm cm}^2/{\rm g}}\right).
\end{align}
Thus, we see that most of the SSHI interactions at $z>6$ would be in the short-mean-free-path and the dark matter would behave more like a fluid. 
Subhalos that sink to radii comparable to the core radius would therefore deposit a significant portion of their orbital kinetic energy in and around the core and impact the gravothermal evolution of the host halo \citep{Silverman:2026}. In addition, they may also shock the core and the gas within it. 

Our 200-particle resolution limit enforces a fixed subhalo mass threshold, meaning more massive hosts have smaller mass ratios ($m_{\rm sub}/M_{\rm host}\gtrsim2\times10^{-4}$ in a $3\times10^{10}\rm \,M_\odot/h$ host versus $\gtrsim10^{-2}$ in a $5\times10^{8}\rm \,M_\odot/h$ host). These low-mass-ratio subhalos sink slowly via dynamical friction and survive in CDM, but they are efficiently evaporated in SIDM. Part of the host-mass trend is therefore a mass-ratio effect. At $z=6$, where we have enough massive hosts to test this, the CDM/s70v0 ratio for subhalos with $m_{\rm sub}/M_{\rm host}>10^{-2}$ rises from $\approx2.0$ to $\approx4.2$ between $M_{\rm vir}\approx10^{9}$ and $10^{10.5}\,M_\odot/h$, compared with $\approx2.2$ to $\approx5.7$ for a fixed mass floor, i.e. a factor of $\approx2.1$ versus $\approx2.6$, so the mass-ratio range accounts for only part of the trend.

The enhanced subhalo disruption in SIDM, and its dependence on host mass and cross section, could provide a way to distinguish DM models at these early times. Subhalos also carry gas, and one may ask whether disrupting more of them changes the gas supply, and hence the star formation, of the host. We estimate an upper limit on this effect in the following section. We note that the hosts in which we can measure substructure ($M_{\rm vir}\lesssim5\times10^{10}\,\rm M_\odot/h$) are less massive than the halos expected to host the most extreme JWST galaxies discussed in Section~\ref{sec:intro}, so our estimate does not bear directly on those systems.

\subsection{Suppressed Substructure and Gas Inflow}
\label{sec:gas-inflow}
\begin{figure*}
    \centering
    \includegraphics[width=\linewidth]{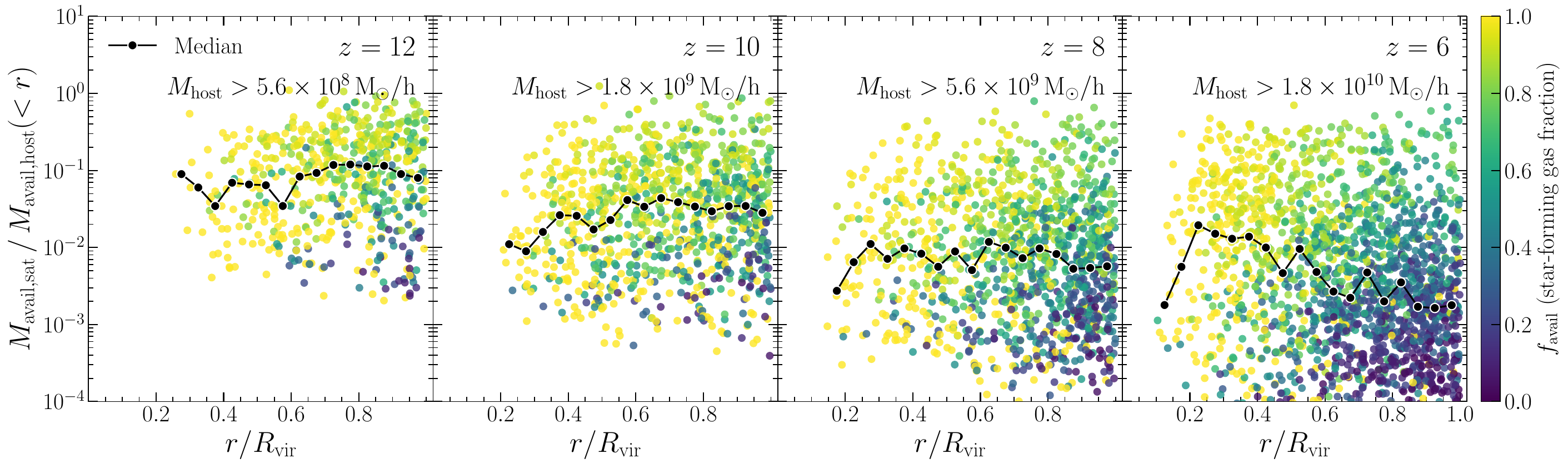}
    \caption{Available gas in TNG50-1 satellites relative to their host, as a function of distance from the host center, at $z = 12$, 10, 8, and 6 (left to right). Hosts are selected in the two highest-mass bins of our \texttt{LB} analysis at each redshift (see Fig.~\ref{fig:nsub-vs-mass} and Appendix~\ref{app:nsub-mass}); the lower bound is quoted in each panel. Each point is a satellite within $R_\mathrm{vir}$, showing the ratio of its available gas to the available gas of the host's central subhalo enclosed within the satellite's radius. Points are colored by the fraction of each satellite's gas that is available (i.e. on the effective equation of state), $f_\mathrm{avail}$. Black points show the median in radial bins of width $0.05\,R_\mathrm{vir}$ (bins with fewer than three satellites are omitted). Satellites without available gas are excluded, though they make up the majority of the satellite population in TNG at these redshifts. Satellite gas is predominantly available, and its contribution relative to the host declines from $\sim$9\% at $z = 12$ to $\sim$0.3\% at $z = 6$ as hosts build up their gas reservoirs.}   
    \label{fig:mgas_sub-mgas_host.pdf}
\end{figure*}

To assess whether enhanced subhalo disruption could supply additional fuel for star formation, we turn to the TNG50-1 hydrodynamic simulation \citep{Pillepich:2019,Nelson:2019} as a complement to our DMO simulations. At each redshift, we select TNG50 host halos in the mass bin matching the two most massive bins of our \texttt{LB} analysis, where SIDM suppression of subhalos is strongest: $8.75 \leq \log_{10}(M_\mathrm{vir}\,/ \rm M_\odot\, h^{-1}) < 9.25$, $9.25$--$9.75$, $9.75$--$10.25$, and $10.25$--$10.75$ at $z = 12$, 10, 8, and 6, respectively. Here $M_\mathrm{vir}$ is taken as TNG's spherical-overdensity virial mass. We define the host's gas to exclude the gas bound to the satellites and unbound gas in the friends-of-friends group. Satellites are subhalos of cosmological origin within $R_\mathrm{vir}$ whose dark matter mass exceeds the 200-particle resolution limit of our \texttt{LB} simulations ($5.6\times10^{6}\,\rm M_\odot / h$, or $\approx18$ TNG50 dark matter particles, i.e. close to the resolution limit of TNG50, so the gas content of the lowest-mass satellites is uncertain). We classify gas as available for star formation if it is star-forming, i.e., it lies on the effective equation of state with a non-zero star formation rate. Figure~\ref{fig:mgas_sub-mgas_host.pdf} shows, for each satellite containing available gas, the ratio of its available gas to the host's available gas enclosed within the radius at which the satellite is located, as a function of $r/R_\mathrm{vir}$. Points are colored by the fraction of the satellite's gas that is available, and black points show the median in radial bins.

Of the total gas mass in satellites, $\sim$85\%, 82\%, 77\%, and 71\% is star-forming (mass-weighted) at $z = 12$, 10, 8, and 6, compared with $\sim$49\%, 46\%, 44\%, and 35\% in the hosts. At $z = 12$, the median satellite with available gas holds $\sim$9\% of the host's available gas enclosed within its radius, nearly independent of radius. This ratio declines at lower redshift, to $\sim$3\%, 0.7\%, and 0.3\% at $z = 10$, 8, and 6, as hosts rapidly build up their own gas reservoirs. However, only a minority of satellites retain any gas, from $\sim$40\% at $z = 12$ to $\sim$13\% at $z = 6$.

In the same mass bins, hosts in our s70v0 model contain on average $\sim$2.5, 5, 26, and 60 fewer subhalos than in CDM at $z = 12$, 10, 8, and 6, respectively. Since the total number of accreted objects is the same (Figure~\ref{fig:nsub-vs-z}), we take this deficit as the number of additional subhalos disrupted.
Because the outer halo gas is largely unavailable for star formation, we normalize by the host's available gas within $0.25\,R_\mathrm{vir}$, where $\sim$81--90\% of the gas is star-forming and $\sim$50--60\% of the host's available gas resides. We estimate the gas that enhanced disruption could supply by multiplying the excess number of disrupted subhalos in our simulations by the mean available gas per TNG50 satellite, averaged over all satellites within $R_\mathrm{vir}$ including gas-free ones. This mean sets the total gas delivered and differs from the median quoted above, which describes only satellites that retain available gas and is measured relative to the host gas enclosed at each satellite's radius. The average satellite carries $\sim$7.9\%, 2.7\%, 0.77\%, and 0.37\% of the host's available gas within $0.25\,R_\mathrm{vir}$ at $z = 12$, 10, 8, and 6, so the gas associated with the additional disrupted subhalos amounts to at most $\sim$14--23\% of the host's central star-forming reservoir
across $6 \leq z \leq 12$ ($\sim$7--14\% when normalized by all available gas within $R_\mathrm{vir}$). The number of disrupted subhalos rises steeply with time while the gas carried by each one falls, so the net effect is roughly constant (within a factor of 2) with redshift.

For context, within $0.25\,R_\mathrm{vir}$ the hosts' available gas exceeds their stellar mass by factors of $\sim$14, 14, 11, and 6 at $z = 12$, 10, 8, and 6, so the hosts are far from having exhausted their own fuel. If the delivered gas is converted to stars with the same efficiency as the host's own reservoir, the stellar mass formed increases by the same $\lesssim$14--23\%; a larger effect would require the delivered gas to form stars far more efficiently than the gas already in place.

Such an increase in efficiency is possible. Because JWST is unlikely to separate star formation in a host from that in its satellites at these redshifts, relocating gas matters only if it changes how efficiently the gas forms stars. The volumetric star formation rate scales as $\dot{\rho}_\star\propto\rho_{\rm gas}^{1.5}$ \citep{Schmidt:1959,Krumholz:2012}, so gas moved from a satellite into the denser host center can form stars faster, and its arrival also raises the density, and hence the star formation rate, of the gas already there. In addition, gas in the shallow potential of a low-mass satellite is more easily removed by stellar feedback \citep{Dekel:1986}, whereas in the deeper potential of the host it can remain available for longer. Enhanced disruption may also deliver this gas earlier than gradual stripping would, so even if the total stellar mass formed were unchanged, star formation would shift toward the higher redshifts that JWST observes.

These estimates should be regarded as upper limits, for four reasons. First, the gas in question is not new fuel. Some 70--85\% of the gas in TNG50 satellites is already star-forming, a higher fraction than in the hosts themselves, so disrupting a satellite chiefly changes where its gas forms stars rather than whether it does; gas that is stripped and mixed into the diffuse halo may even form stars less readily than if it had remained bound. Second, we multiply the excess number of disrupted subhalos by the mean gas mass per satellite, and that mean is dominated by the few most massive satellites. By number, the subhalo population, and hence the deficit in SIDM, is dominated by objects near our resolution limit, many of which lie near or below the atomic-cooling threshold and are gas-free (60--87\% of the TNG50 satellites in our sample retain no star-forming gas), whereas the most massive satellites sink by dynamical friction and merge in CDM and the differences from SIDM may not be large. Third, we assumed that all of the released gas reaches the central region without being shock-heated or ram-pressure stripped along the way. But, gas-bearing satellites are almost entirely absent within $0.25\,R_\mathrm{vir}$ in TNG50, indicating that even in CDM satellites lose much of their gas before reaching the host's star-forming core, and this removal of gas is largely independent of whether the dark matter subhalo survives. Fourth, the gas contents are taken from a CDM simulation; cored and partially evaporated SIDM subhalos may bind their gas more weakly and lose it at larger radii still. We conclude that the gas carried by the additional subhalos disrupted in SIDM is a small perturbation to the star-forming reservoir of the host, at the level of $\lesssim$10--20\% and probably well below that.

Infalling subhalos can also affect star formation without delivering any gas, by perturbing the gas already in the host. In simulations of interacting gas-rich galaxies, tidal torques drive gas inward, and tidal compression and compressive turbulence raise the fraction of dense gas, producing bursts of star formation \citep{Mihos:1996,Renaud:2014}; enhanced star formation is observed in close galaxy pairs locally \citep{Ellison:2008} and is recovered in cosmological simulations \citep{Patton:2020}. 
The strength of the induced burst depends steeply on the mass ratio of the encounter \citep{Cox:2008} and on the gas content of the galaxies and turbulence of disks \citep{Fensch:2017}. Observationally, enhanced star formation in close galaxy pairs has been reported out to $z\sim8$ \citep{Duan:2026}, and interactions are common among low-mass galaxies at $z\sim5$--6 and may contribute to their bursty star formation histories \citep{Asada:2024}. 
These studies concern galaxies in more massive halos than the hosts analyzed here, so they establish that the mechanism operates but their strength in our mass and redshift range is unknown. Self-interactions can modify these expectations because of the dramatically different subhalo life cycle~\citep{Zeng:2022,Klemmer:2026ivv}, which is reflected in the subhalo mass function differences we see. 
We need simulations of SIDM with baryons, which are currently being run,  to explore this further.

\subsection{Gravothermal Collapse}
\label{sec:gravothermal-collapse}
Beyond the enhanced disruption of subhalos, a second and distinct consequence of self-interactions is the gravothermal evolution of the host halos themselves. Scattering conducts heat inward from the hotter outskirts, expanding the initially cooler core; once the core becomes hotter than its surroundings the heat flow reverses and the core contracts and loses energy in a runaway process known as gravothermal collapse \citep{Balberg:2002ue,Outmezguine:2022bhq}. For isolated halos the collapse time can fall well below the Hubble time, which has motivated collapse as a channel for forming the black hole seeds invoked to explain the little red dots as discussed in Section~\ref{sec:intro}.

By applying the analytic prescription to NFW fits in the \texttt{LB} CDM catalog at $z=6$, for the case of a constant cross section of $70 \, \rm cm^2/g$, we find that 65 of the 98,739 halos above our resolution limit ($N_{\rm particles} >200$) are predicted to collapse within the age of the Universe by $z=6$. Requiring a minimum of $10^4$ particles per halo leaves 14 candidates out of 1,613 halos. Imposing a stricter $10^5$-particle threshold, motivated by the numerical convergence requirements identified by \citet{Palubski:2024} and \citet{Mace:2024}, leaves 3 out of 85.~\footnote{These numbers increase to 151, 44, and 9 at each respective resolution when a value of $C=0.84$ is used, so the fraction of the best-resolved halos rises from $\sim$3.5\% to $\sim$11\%.} Predicted candidates are therefore rare overall ($\sim$0.07\% and 0.9\% of halos at the 200- and $10^4$-particle thresholds) but make up a larger fraction of the best-resolved halos ($\sim$3.5\% at $10^5$ particles).
If $t_{\rm coll}$ is instead compared with the time since each halo first reached 10\% of its $z=6$ mass, these numbers drop to 34, 3, and 1 at the 200-, $10^4$-, and $10^5$-particle thresholds, respectively. Because so few halos reach the resolution required by the aforementioned standard, it is reasonable to expect that the gravothermal evolution of most halos in our simulations would be impacted by numerical effects. It is interesting to ask whether we see the onset of the core collapse phase in any of our halos, which only takes a fraction of the time to reach the end stage of gravothermal collapse. A halo beginning to undergo the phase where the core shrinks should show an enhanced central density relative to its core expansion phase without necessarily getting close to or exceeding the CDM densities.

\begin{figure}
    \centering
    \includegraphics[width=\linewidth]{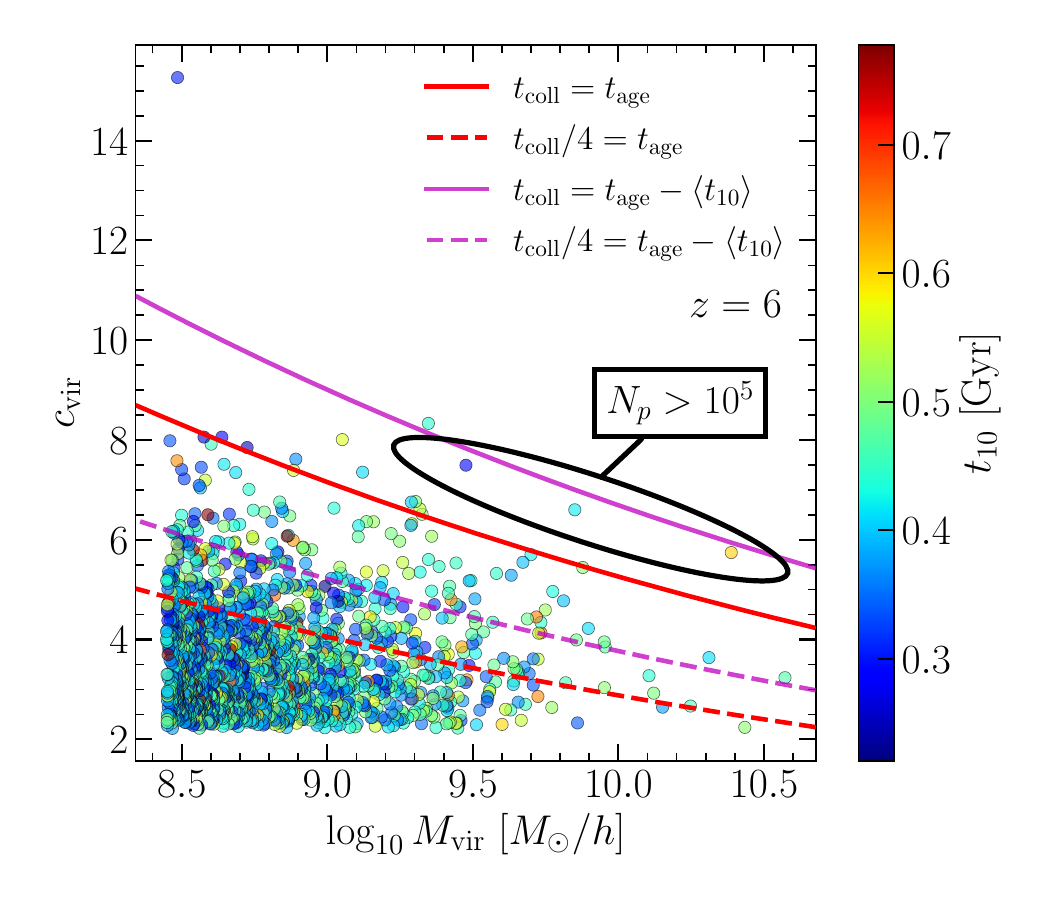}
    \caption{Concentration versus virial mass for distinct halos with $N_p > 10^4$ in the \texttt{LB} CDM simulation at $z=6$, colored by $t_{10}$, the cosmic time at which the halo first reached 10\% of its $z=6$ mass. Red lines mark where the predicted gravothermal collapse time for $\sigma_0/m = 70~{\rm cm^2\,g^{-1}}$ ($C=0.6$) equals the age of the Universe: halos above the solid line have $t_{\rm coll} \leq t_{\rm age}$, and the dashed line marks $t_{\rm coll}/4 = t_{\rm age}$. Magenta lines show the same thresholds with the clock started at the median formation time, $t_{\rm coll} = t_{\rm age} - \langle t_{10}\rangle$ (solid) and $t_{\rm coll}/4 = t_{\rm age} - \langle t_{10}\rangle$ (dashed). Point size increases from halos below the red dashed line to the candidates above the red solid line. Circled halos are the $t_{\rm coll} \leq t_{\rm age}$ candidates with $N_p > 10^5$, the best-resolved halos in the sample.}
    \label{fig:tcollapse}
\end{figure}

Figure~\ref{fig:tcollapse} showcases collapse candidates in the $c_{\rm vir}$--$M_{\rm vir}$ plane at $z=6$ ($t_{\rm age}\approx1$ Gyr), where the virial concentration, $c_{\rm vir}$, is the ratio of the virial radius to the scale radius, $r_{\rm s, Kly}$  \citep{klypin:2011,Behroozi_2012a}.  We include all distinct halos above the $10^4$-particle resolution threshold. The red solid line marks $t_{\rm coll} = t_{\rm age}$, so the 14 halos above it are collapse candidates; the three with more than $10^5$ particles are circled. The red dashed line marks $t_{\rm coll}/4 = t_{\rm age}$, and the 405 halos above it ($\sim$25\% of 1,613) would be expected to be past maximum core expansion had they evolved in isolation. For reference, analytic models of isolated spherically-symmetric SIDM halos predict core-expansion phase ends $\approx 0.15\,t_{\rm coll}$ irrespective of the particle physics model \citep{Outmezguine:2022bhq,Nadler:2025-cozmicIII,Nadler:2025}.

Using $t_{\rm age}$ as the clock assumes each halo has been self-interacting at its $z=6$ structure since the Big Bang. 
Neglecting the formation time (in using the full $t_{\rm age}$ for the SIDM evolution) is unlikely to be correct. At late times this is a small error, but at $z=6$ our halos assemble their mass over a large fraction of $t_{\rm age}$. To quantify this, we consider a formation time $t_{10}$, the cosmic time at which the halo's main progenitor first reached 10\% of its $z=6$ mass, following the most-massive-progenitor branch through the merger tree and interpolating linearly in time between the two snapshots that bracket the threshold. The median $t_{10}$ is $\approx 0.42$ Gyr, $\sim$45\% of $t_{\rm age}$. Halos in Figure~\ref{fig:tcollapse} are colored by $t_{10}$; earlier-forming halos are slightly more concentrated and thus more likely to collapse. If each halo's clock instead starts at its own $t_{10}$, only 3 halos satisfy $t_{\rm coll} \leq t_{\rm age} - t_{10}$ (one with $N_p > 10^5$), and 134 ($\sim$8.3\%) satisfy $t_{\rm coll}/4 \leq t_{\rm age} - t_{10}$. The magenta lines show the same two thresholds evaluated with the median clock, $t_{\rm age} - \langle t_{10}\rangle \approx 0.51$ Gyr. What this analysis shows is that the merger history has a significant impact on the evolution of halos up to $z=6$ and analytic estimates are unlikely to be correct. Even at late times, it is known that analytic estimates are biased when mergers are not included~\cite{Raut:2026asu}.

\begin{figure*}
\centering    \includegraphics[width=\textwidth]{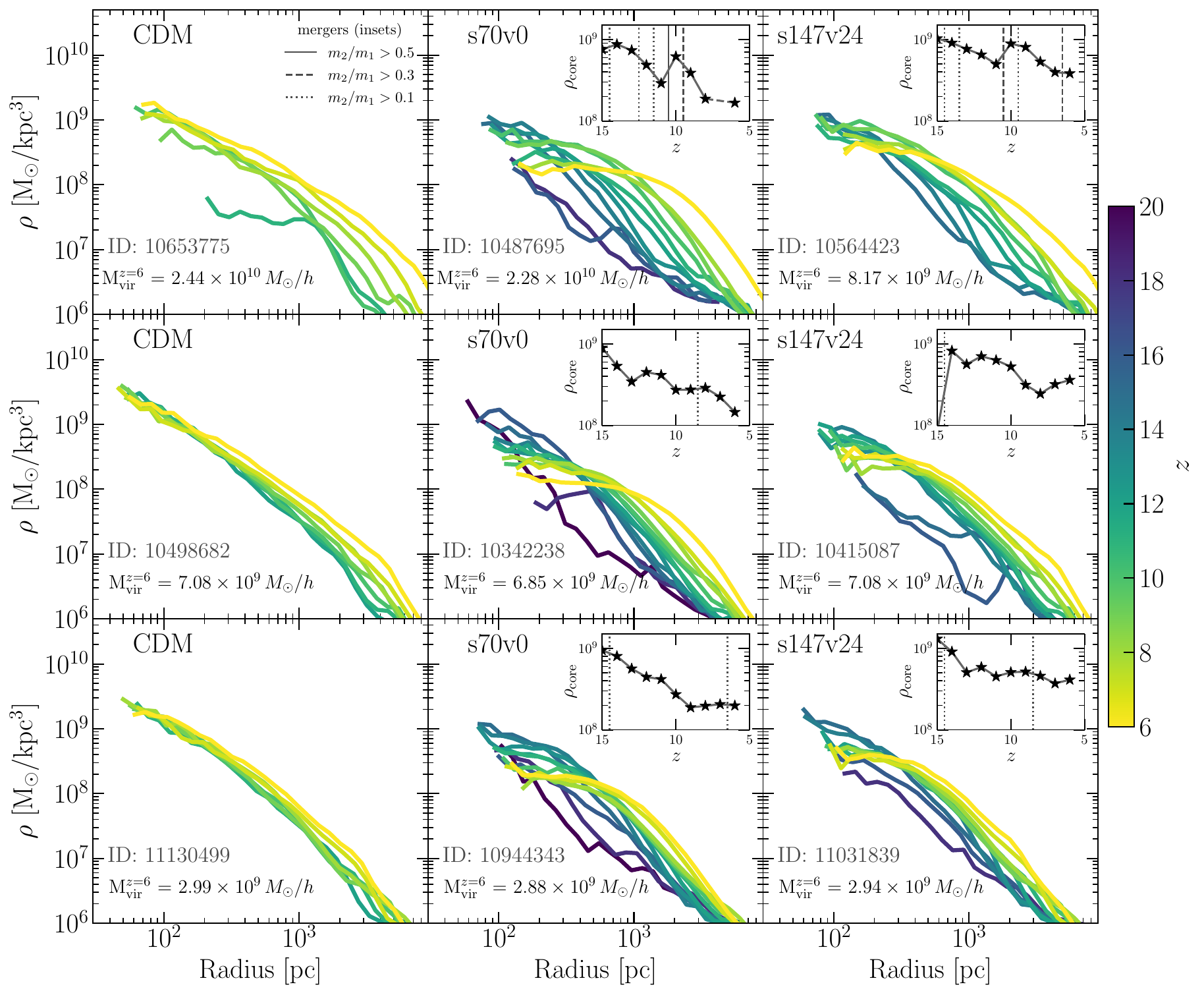}
    \caption{Density profile evolution of the halos with $N_{\rm p} \geq 10^5$ predicted to collapse by $z=6$ under the analytic prescription for s70v0 (circled in Figure~\ref{fig:tcollapse}). Columns show CDM (left), s70v0 (center), and s147v24 (right), and each row follows a single halo matched across the three models. Profiles are given in physical units and colored by redshift from $z=20$ to $z=6$. Each panel lists the halo ID and its virial mass at $z=6$. Insets in the SIDM panels show the evolution of the physical core density $\rho_{\rm core}$ (in ${\rm M_\odot\,kpc^{-3}}$), defined within the innermost 200 particles. Vertical lines in the insets mark the most massive merger at each snapshot, with mass ratios $m_2/m_1 > 0.5$ (solid), $>0.3$ (dashed), and $>0.1$ (dotted). None of the s70v0 halos shows the sustained rise in central density expected from gravothermal collapse by $z=6$.}
    \label{fig:collapse-candidates}
\end{figure*}

The full temporal evolution of halos with at least $10^5$ particles and a predicted collapse timescale below the age of the Universe at $z=6$ (circled, Figure~\ref{fig:tcollapse}) is given in Figure~\ref{fig:collapse-candidates}. DM models are organized by columns: CDM (left), s70v0 (center), and s147v24 (right) and each row is its own halo matched across the models. A core density, $\rho_{\rm core}$, evolution inset is included for the SIDM models, where the core is defined as the innermost 200 particles. The inset includes vertical lines indicating the most massive merger at that snapshot with solid lines corresponding to a merger ratio of $>0.5$, dashed a ratio of $>0.3$, and dotted a ratio of $>0.1$. These halos are expected to have undergone gravothermal collapse according to the analytic prescription for s70v0, while s147v24 matched halos are included for comparison. Upon analyzing the corresponding radial density profiles the s70v0 models appear to be in the core-expansion phase, with no signs of an increase in core density by $z=6$. 
Notably, only the most massive candidate experiences major mergers (mass ratio $>0.3$) after $z=15$; the other two experience only minor mergers and yet show a steady decline in core density.
The timing of this halo's last major merger differs between the models: it occurs between $z=8$ and $z=7$ in s70v0 and between $z=7$ and $z=6$ in s147v24, while in CDM the secondary is still a distinct subhalo at $z=6$. The s147v24 counterpart is therefore caught just after coalescence, and its \textsc{Rockstar} virial mass at $z=6$ ($8.2\times10^{9}\rm \,M_\odot/h$) falls below the combined mass of its distinct progenitors one snapshot earlier ($\approx1.1\times10^{10}\rm \,M_\odot/h$); we quote the \textsc{Rockstar} value for consistency with the other panels but note here it is underestimated.
On the other hand, the s147v24 halo in the middle row exhibits signs that it's core expansion phase could be ending, with its core density rising over the last two snapshots; the rise is, however, well below the factor of 3 that we require in Appendix~\ref{app:collapse_search}, and we do not count it as the onset of collapse.

\begin{figure*}
    \centering
    \includegraphics[width=\linewidth]{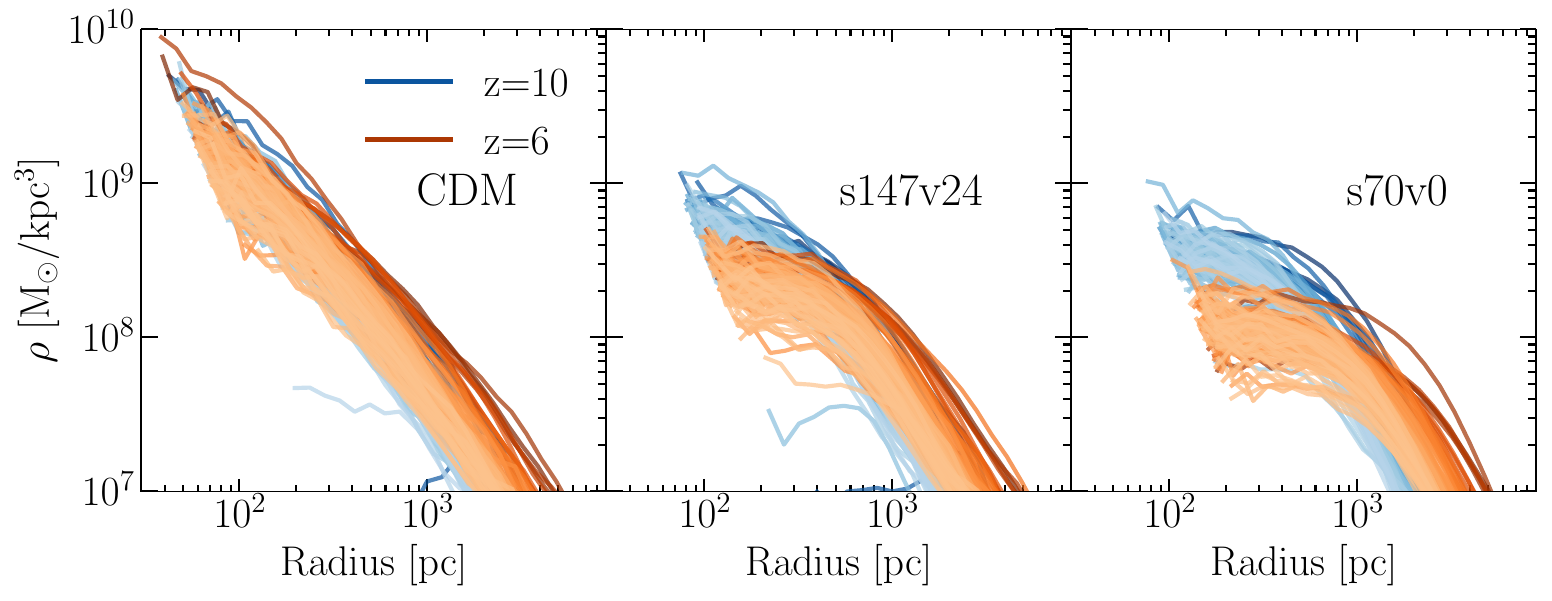}
    \caption{Radial density profiles (in physical units) for the 100 most massive host halos, assuming CDM, a velocity dependent cross section of $\sigma/m = 147 \,\mathrm{cm^2/g}, w=24\,\mathrm{km\,s^{-1}}$, and a constant cross section of $\sigma/m = 70 \,\mathrm{cm^2/g}$. The profiles are largely unchanged in CDM, however as the effective cross section is increased the profiles start to core as time evolves. There are no clear signs of gravothermal collapse in our sample.}
    \label{fig:densityprofile}
\end{figure*}

We expand our analysis to the top 100 most massive host halos (see Figure~\ref{fig:densityprofile}), each comprising at least $9\times10^4$ particles, comfortably above the $10^3$-particle threshold and approaching the strictest $10^5$ standard discussed above in Figure~\ref{fig:densityprofile}. We highlight two representative redshifts, $z=10$ and $6$. We find that in the case of CDM the density profile is largely unchanged across the redshifts explored, as expected for purely gravitational interactions in a DMO simulation. For the SIDM models, as the effective cross section is increased, a few $\rm cm^2/g$ for the velocity dependent cross section at the velocity scales probed here to the constant 70 $\rm cm^2/g$ (see Appendix~\ref{app:sigma-eff}), we find that halos have lower central densities, indicating they are deeper in the core expansion regime by $z=6$, with no clear signs of collapsed halos (e.g. densities far exceeding their previous densities at $z=10$, or their CDM counterpart). 

This picture, central densities decreasing but never approaching collapse by $z=6$, and thus deeper in the coring regime, can be sharpened by tracking each halo's evolution continuously rather than at two fixed epochs. We show in Figure~\ref{fig:shrimp_plot} the evolution of our sample to $z=6$ in the $\rho_{\rm c}$--$r_{\rm c}$ plane. We exclude halos with a concentration below one standard deviation from the median ($c_{\rm vir} \sim 2$) and those for which an NFW halo is a poor fit, as the analytic prescription requires input from NFW parameters, leaving 80 halos in the sample. The color bar indicates the concentration of the halos. Halos trace a characteristic curve in this plane: they enter on the lower track as they approach coring, with decreasing $\rho_{\rm c}$ and increasing $r_{\rm c}/r_{\rm s, Kly}$ (where $r_c$ is the core radius). Upon reaching minimum core density and maximum core radius, halos turn around and follow the upper track as they undergo gravothermal collapse.

We show the median track followed by our halo sample as the black dotted line, where each point on the line corresponds to a different snapshot/redshift. Our halos start, interestingly, from the lower left (likely due to resolution effects at early times), after which they follow the track and approach coring. This figure shows that by $z=6$, most halos are deep in the coring phase, but that they have not quite turned around and started to undergo gravothermal collapse. In Appendix~\ref{app:collapse_search} we test this directly for all halos with at least $5\times10^{4}$ particles at $z=6$, searching each halo's main branch for a rise in central density of more than a factor of 3 above its minimum after $z=12$ that is not caused by a major merger, and find none.

The gravothermal evolution of the core density may affect what the host galaxies of such halos might look like. In cosmological hydrodynamic zoom-in simulations of dwarf galaxies, \citet{Cruz:2026} find that the stellar half-light radius closely tracks the dark matter core radius with SIDM galaxies growing larger than their CDM counterparts while their cores expand, and becoming more compact once core collapse sets in. Although this work analyzes halos at low-redshift the same core evolution governs our high-redshift halos. This suggests that galaxy sizes and morphologies could offer a probe of the underlying DM model in the high-redshift Universe as well.

\subsection{Effects of hierarchical assembly on gravothermal collapse}\label{sec:mergers}

\begin{figure}
    \centering
    \includegraphics[width=\linewidth]{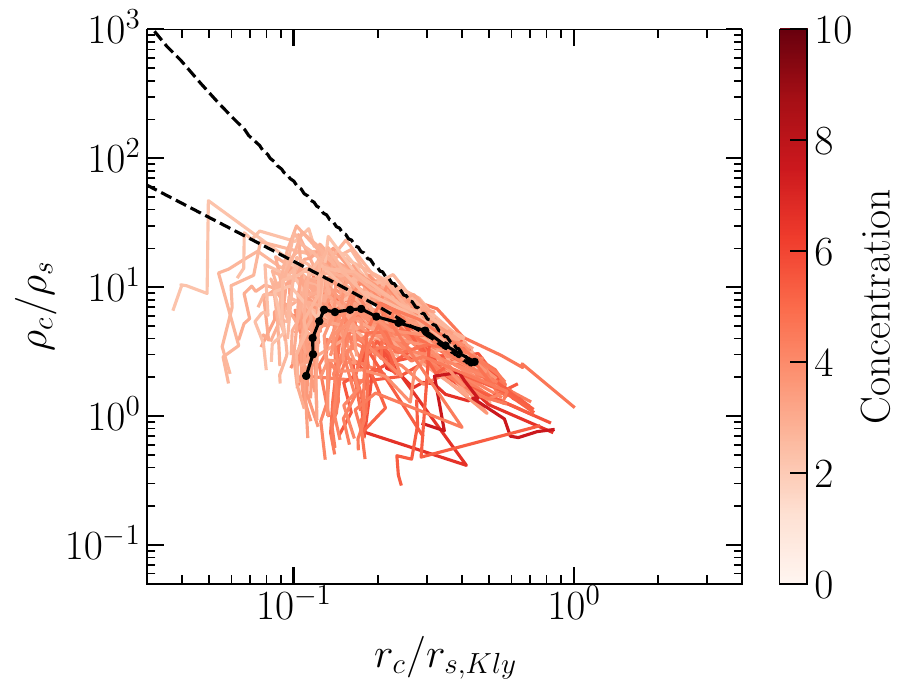}
    \caption{The 80 halos, out of the 100 most massive hosts at $z=6$, with measured core parameters that pass the cuts discussed in the text, in the core-parameters plane. The lines are shaded by concentration with the median values at each time step given as the dotted black line, while the dashed black line represents the analytic prediction. The median track approaches the analytic curve during core expansion; no halo in our sample turns around toward collapse.
    }
    \label{fig:shrimp_plot}
\end{figure}

\begin{figure}[h!]
    \centering
    \includegraphics[width=\linewidth]{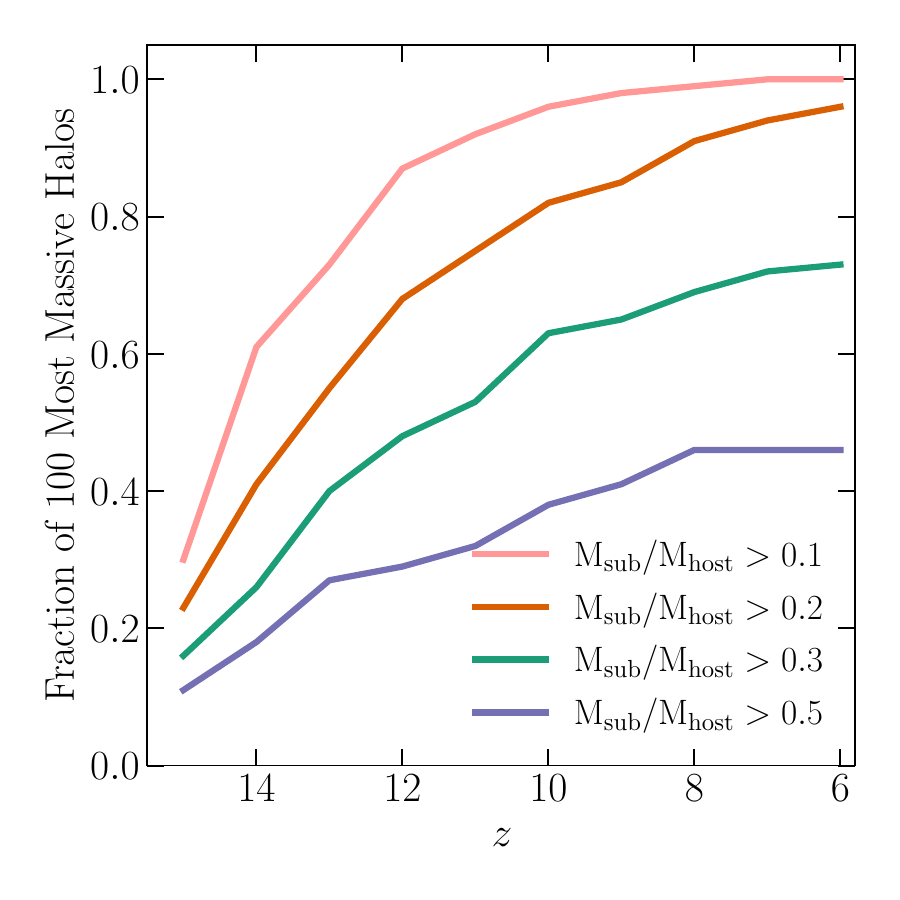}
    \caption{Cumulative fraction of our 100 most massive host halos at $z=6$ that have experienced at least one merger above a given mass ratio, $M_{\rm sub}/M_{\rm host}$, by a given redshift, beginning at $z=15$. Curves show thresholds of $M_{\rm sub}/M_{\rm host} > 0.1$, $0.2$, $0.3$, and $0.5$.}
    \label{fig:merger-fraction}
\end{figure}

Taken together, Figures~\ref{fig:collapse-candidates}, ~\ref{fig:densityprofile}, and~\ref{fig:shrimp_plot} show that our SIDM halos enter the coring phase but do not collapse by $z=6$, even though the analytic prescription predicts a population of collapse candidates (Figure~\ref{fig:tcollapse}). We argue that this may be a direct consequence of the merger-dominated environment in which these halos assemble. Figure~\ref{fig:merger-fraction} shows the cumulative fraction of our 100 most massive host halos at $z=6$ ($M_{\rm vir}\in[2.6\times10^9,\,3.5\times10^{10}]\,{\rm M_\odot} \rm /h$, the sample used in Figures~\ref{fig:densityprofile} and~\ref{fig:shrimp_plot}) that have experienced at least one merger above a given mass ratio, $M_{\rm sub}/M_{\rm host}$, after $z=15$. We begin this census at $z=15$, as earlier, these halos are still forming from comparably small progenitors, so nearly every merger is a high-mass-ratio event, and counting them would inflate the merger fractions. Starting at $z=15$ therefore makes the fractions conservative. By $z=6$, essentially all ($\sim100\%$) have experienced a merger with $M_{\rm sub}/M_{\rm host}>0.1$, a fraction that saturates by $z\sim8$, while more than $95\%$, $\sim73\%$, and $\sim46\%$ have experienced mergers with $M_{\rm sub}/M_{\rm host}>0.2$, 0.3, and 0.5, respectively. Substantial mergers are therefore the norm for halos in this mass range at these redshifts.

This matters because the isolated-halo collapse time, $t_{\rm coll}\approx400\,t_{c,0}$, assumes that the core evolves undisturbed. Mergers inject kinetic energy into the host and can delay collapse, consistent with the zoom-in simulations of \citet{Silverman:2026}, who find that more massive mergers are more likely to impact collapse, while merger radiality and infall time also play a role. The relevant quantity is therefore how long a halo remains undisturbed. The median latest time at which our halos experience a merger with $M_{\rm sub}/M_{\rm host}>0.2$, 0.3, and 0.5 is $z=8$, 9, and 10, respectively, i.e. only $\sim0.3$, 0.4, and 0.5\,Gyr before $z=6$, comparable to the collapse timescales of the predicted candidates in Figure~\ref{fig:tcollapse} ($t_{\rm coll}\sim0.2$--$0.9$\,Gyr). By any reasonable accounting, then, a genuinely quiescent window, one free of major mergers ($M_{\rm sub}/M_{\rm host}>0.3$), is the exception rather than the rule for halos in this mass range at these redshifts. Our snapshots are spaced by $\Delta z=1$ over $6\leq z\leq16$, i.e. $\sim70$--$170$\,Myr apart at $z\leq10$, so merger times are resolved only to roughly one such interval, and mergers that complete between snapshots may go unrecorded or be blended with others. Finer time sampling would therefore likely find more recent major mergers and shorter quiescent windows than quoted here, which would strengthen this conclusion.

We caution that major mergers are unlikely to be the whole story: two of the three best-resolved collapse candidates in Figure~\ref{fig:collapse-candidates} experience no merger above a mass ratio of 0.3 after $z=15$, yet show no sign of collapse. More generally, halos at these redshifts also grow rapidly through minor mergers and smooth accretion, increasing their mass several-fold over a time comparable to $t_{\rm coll}$ (compare the values of $t_{10}$ in Figure~\ref{fig:tcollapse}). The assumption of an isolated halo of fixed mass that underlies the analytic calculation therefore fails even in the absence of major mergers.

We do not have the time resolution to study orbital properties and infall time in detail, which are important quantifiers of whether a merger is sufficient to delay collapse \citep{Silverman:2026}. A sample extending beyond the six halos considered in \citet{Silverman:2026}, together with longer simulation times and higher resolution than achieved here, would help quantify the relationship between merger ratio and collapse delay more systematically.

We stress that this does not preclude collapse at later times. \citet{Silverman:2026} find that mergers occurring sufficiently early in a halo's gravothermal evolution, i.e. before maximum core expansion, do not permanently suppress collapse, just delay it. Given how massive and frequent mergers are for halos with $M_{\rm vir} > 2.6\times10^9\,{\rm M_\odot} / \rm h$ between $z=15$ and 6 (Figure~\ref{fig:merger-fraction}), it is perhaps unsurprising that our density profiles instead show halos still actively evolving through the core-expansion phase at $z=6$ (Figure~\ref{fig:shrimp_plot}). Whether these halos ultimately collapse depends on their future merger history. If major mergers subside after $z=6$, the conditions for gravothermal collapse could be met on timescales accessible to lower-redshift observations. This makes our high-redshift halo population an interesting target for follow-up zoom-in simulations evolved to $z=0$.

We conclude this section with two caveats. First and foremost, numerical convergence studies find the collapse timescale to vary with resolution in N-body simulations \citep{Palubski:2024,Mace:2024}. In particular, even for halos with $10^6$ particles a $\sim10\%$ scatter between different ICs is found \citep{Palubski:2024}, while a $\sim3\%$ scatter between realizations of the same IC has also been found~\citep{Mace:2024}. The 100 most massive hosts at $z=6$ span $9\times10^4$--$1.3\times10^6$ particles within their virial radii, thus only the most massive halos reach this benchmark. While we should be able to resolve the onset of collapse, i.e. a steepening density profile post core expansion, we cannot rule out numerical suppression entirely. It is possible that some fraction of our sample would show collapse signatures when run at a higher resolution. 
Secondly, a larger comoving volume than the one we simulate here would contain more halos in quieter, more isolated (under-dense) environments and more halos in the high-concentration tail, both of which favor faster collapse.

\subsection{Gravothermal collapse and little red dots}
\label{sec:lrd}

The results of the previous section bear directly on the collapse-seeded explanation for the LRDs introduced in Section~\ref{sec:intro}. For instance, the work by \citet{Jiang:2025jtr} uses semi-analytic modeling to conclude that gravothermal collapse of SIDM halos can potentially seed SMBHs assuming a 100\% duty cycle for their velocity dependent cross section ($\sigma/m = 30 \,\mathrm{cm^2/g}, w=80\,\mathrm{km/s}$). Furthermore, they find that the BHs must form at redshifts above $\gtrsim 8.5$ with mass of $M_{\rm vir} \sim 10^{6.5 - 8.5} \rm M_\odot$. Their cross section is lower than that in the SIDM models we simulate, so it is not immediately apparent if the  merger-driven delay of core collapse in our sample will be relevant for them. However, an order of magnitude calculation indicates that highly radial mergers would have an impact for the densest cored halos even for a cross section of $10~\rm cm^2/g$, as Eq.~\ref{eq:smfp-core} shows. 
In general, we expect all mergers to slow the gravothermal evolution \citep{Raut:2026asu}.

This is not to say that gravothermal collapse is excluded in the early Universe; our results imply only that it is rare. Quantitatively, finding no collapsing halo among the 268 (265) halos with more than $5\times10^4$ particles in s70v0 (s147v24) limits the fraction that have begun to collapse by $z=6$ to $\lesssim1\%$ at 95\% confidence, subject to the resolution caveats above.
Qualitatively, this rarity is consistent with the seeding requirements for the LRDs. 
Photometric and spectroscopic data suggest that the number density of LRDs is $n_{\rm LRD}\sim 2\times10^{-5} \, \rm cMpc^{-3}$ at redshifts between $3\lesssim z \lesssim 6$ \citep{Zhuang:2026} while  $10^{-4}$ is quoted between $4\lesssim z\lesssim8.5$ \citep{Kokorev:2024,Kocevski:2025}, roughly two
orders of magnitude above that of UV-selected quasars and about $1\%$ of galaxies of the same UV magnitude \citep{InayoshiHo2025}. Their abundance rises with cosmic time from $z\gtrsim8$, peaks at $z\sim6$--$7$, and falls steeply below $z\sim4$ \citep{labbe2023,Kocevski:2025,Ma2025,InayoshiHo2025}. If we take the peak LRD comoving density as a lower limit on the density of halos that host seeds, then the fraction of candidate halos that must be seeded is $f_{\rm seed}\gtrsim 3 \times 10^{-4}\,(n_{\rm LRD}/10^{-4}~{\rm cMpc^{-3}})\,[n_{\rm halos}(z_{\rm s})/1~{\rm (cMpc/h)^{-3}}]^{-1}$,  where $n_{\rm halos}(z_{\rm s})$ is the comoving density of halos in the mass range where seeding operates, evaluated at the seeding redshift $z_{\rm s}$, which can be obtained from the mass functions plotted in Figure~\ref{fig:hmf}. For example, if the seeds are produced at $z_s = 12$ in $10^8 \Msun \rm /h$ halos, then $f_{\rm seed} \gtrsim 2 \times 10^{-4}$ taking $n_{\rm halos} = {\rm d}n/{\rm d}\ln M$ for $10^8 \Msun \rm /h$ at $z=z_s$. Similarly, for $10^9 \Msun/ \rm h$ halos at $z_s=8$, the above estimate gives $f_{\rm seed} \gtrsim 5 \times 10^{-4}$. These rough estimates assume that all seeds form at a single redshift in a single halo mass range; seeding is likely spread over a range of redshifts and halo masses, lowering the required fraction at any one epoch and mass. 

If the fraction of halos that have core collapsed is close to this lower limit, then we would not expect our cosmological boxes to have these rare halos. Indeed, our upper limit of $\sim$1\% on the collapsed fraction is a few tens of times larger than the minimum $f_{\rm seed}$ fraction identified above (with caveats), so our simulations cannot test the seeding scenario directly.
Instead, we would need zoom-in simulations of regions selected from a much larger (lower resolution) cosmological box. To do so, we would need to identify the halos likely to collapse fast, which points towards high concentration halos.  
Beyond halo concentration, the fraction of halos that would get to the final stage of gravothermal collapse can depend on the baryonic physics, the tidal evolution and the particle physics of the dark matter model. 
A condensed central baryonic mass deepens the gravitational potential and accelerates the onset of gravothermal instability relative to a DMO halo \citep{Robles:2019,Sameie:2018}, potentially leading to SMBH seeds \citep{Feng:2021,Feng:2025rzf}. Full hydrodynamical simulations can probe whether baryon-assisted collapse is realized for $z>6$.
Tidal stripping accelerates core collapse, so subhalos are expected to collapse faster than isolated halos of the same mass \citep{Nishikawa:2020}, but our resolution does not allow us to follow their gravothermal evolution. Collapsed subhalos could seed intermediate-mass black holes that are then delivered to the host center by dynamical friction. Whether such seeds reach the center within the first Gyr is an open question for higher-resolution simulations.

Other possible avenues to obtain gravothermal collapse in the early Universe involve extending the SIDM model beyond just elastic scattering of one kind of DM particle. \citet{Roberts:2025poo} invoke a subdominant, ultra-strongly self-interacting fraction of the dark matter, distinct from and far more strongly coupled than the bulk population, which collapses on a correspondingly shorter timescale. Furthermore, including dissipation in the DM scattering can lead to quicker gravothermal evolution \citep{Shen:2021}, such models have been explored to seed early SMBHs \citep{Shen:2026}. It would be interesting to include these types of models in future cosmological simulations and constrain the model space that agrees with high-z observations, including LRDs.

Recent work has proposed that a SMBH seed stemming from gravothermal collapse can accrete dark matter around it and reach masses of $\sim$5--12\% of the host halo mass well within 2 Gyr \citep{Carton-zeng:2026}, which could lead to the high SMBH-to-stellar mass ratios found by JWST. 

Finally, the majority of LRDs are observed between $4\lesssim z\lesssim9$ \citep{labbe2023,Kokorev:2024}, with the bulk of the population at $z<6$, which is outside the redshift range probed here. Hence, extending our simulations to lower redshift to study the bulk of the observed sample is a natural follow-up.

\section{Discussion and Conclusions}
\label{sec:conclusions}

We have investigated the effect of self-interactions on dark matter halos in the first billion years of the Universe using a suite of cosmological N-body simulations spanning multiple box sizes, resolutions, and cross sections, complemented by the TNG50-1 hydrodynamic simulation to estimate the gas carried by disrupted subhalos. Our main findings are as follows:

\begin{enumerate}

\item \textbf{Large-scale structure formation is comparable between CDM and SIDM.} The halo mass function (Figure~\ref{fig:hmf}) agrees across CDM and both SIDM models at all four redshifts probed ($z=12,10,8,6$), with SIDM-to-CDM ratios within $\lesssim5\%$ (velocity-dependent) and $\lesssim10\%$ (constant cross section) of unity, and in good agreement with analytic predictions calibrated to high redshift. 

\item \textbf{Self-interactions are imprinted at early times, with differences in halo shape extending as far back as $z\approx 15$}. Halos in our SIDM models are systematically rounder than their CDM counterparts, with clear separation already present by $z=15$ and persisting through $z=6$ (Figure~\ref{fig:shapes}), and the constant cross section model is rounder than the velocity-dependent one. This isotropization indicates that self-interactions are dynamically important within a few hundred Myr of halo assembly, far earlier than typically probed in SIDM studies.

\item \textbf{Subhalo suppression is also apparent at early times and grows with host mass.} $N_{\rm total}$ remains similar between CDM and SIDM at all redshifts, while the average number of surviving subhalos in SIDM falls increasingly behind CDM along the main branch, reaching $\sim$25\% of the CDM count at $z=6$ for s70v0 (Figure~\ref{fig:nsub-vs-z}). This difference is driven largely by the growth of the host mass (since the suppression is mass-dependent), with CDM-to-s70v0 ratios of $\sim$3, 4, 6, and 5 in the highest-mass bin at $z=12$, 10, 8, and 6 (Figure~\ref{fig:nsub-vs-mass} and Appendix~\ref{app:nsub-mass}), and it does not increase with time at fixed host mass. The effects for s147v24 lie in between that of CDM and s70v0.

\item \textbf{Enhanced subhalo disruption could 
impact the star formation histories} Combining the subhalo deficit in s70v0 with the gas content obtained from TNG50-1 satellites, the additional disrupted subhalos carry at most about $20$\%
of the host's central star-forming gas at $6 \leq z \leq 12$. The actual increase probably sits well below this number, considering satellites lose much of their gas before reaching the host center and the subhalo deficit is dominated by gas-poor objects near our resolution limit. A larger effect on star formation would require the relocated gas to form stars more efficiently or for the increased central mergers to enhance star formation, which will be tested with our ongoing SIDM hydrodynamic simulations.

\item \textbf{We find no realized gravothermal collapse in our simulations by $z=6$; instead, halos are deep in the core-expansion phase of gravothermal evolution.} The analytic isolated-halo prescription predicts a population of collapse candidates (65 of 98,739 distinct halos above our resolution limit, and 3 of the 85 with at least $10^5$ particles, for $C=0.6$; Figure~\ref{fig:tcollapse}). 
Because early halos assemble most of their mass shortly before $z=6$, starting the clock at each halo's formation time ($t_{10}$) reduces these numbers to 34 and 1. 
Analyzing the most resolved collapse candidates, we find that instead the halos are in the core-expansion phase with no turn-around observed (Figure~\ref{fig:collapse-candidates}). Furthermore, the analyzed sample of density profiles (Figure~\ref{fig:densityprofile} and Appendix~\ref{app:collapse_search}) and $\rho_{\rm c}$--$r_{\rm c}$ diagnostic (Figure~\ref{fig:shrimp_plot}) show halos still proceeding through the core-expansion phase.
We argue that this may be a consequence of the merger-dominated assembly of early halos; each of our 100 most massive hosts has experienced a merger with $M_{\rm sub}/M_{\rm host}>0.1$ by $z=6$, and more than 95\%, 73\%, and 46\% have exceeded thresholds of 0.2, 0.3, and 0.5, respectively (Figure~\ref{fig:merger-fraction}). However, only our most massive halos reach $\sim10^6$ particles, so we cannot entirely distinguish this merger-driven delay from resolution-driven suppression. We also cannot follow collapse in subhalos, which could proceed faster (Section~\ref{sec:lrd}). Finally, rare collapse that proceeds in quieter environments are not captured because of the lack of statistics. Thus we are unable to ascertain the fraction of halos that have reached the end stages of core collapse by $z=6$ in this study. For our best resolved halos (largest mass), we find that the fraction of well-resolved halos that have entered the core-collapse phase by $z=6$ is $<1\%$, in sharp disagreement with analytic expectations for isolated halos.  

\end{enumerate}

Taken together, these results paint a consistent picture of \emph{where}, not \emph{whether}, self-interactions matter in the early Universe: large-scale halo abundance and total accretion history are comparable between CDM and SIDM, while every diagnostic sensitive to internal dynamics (e.g. shape, subhalo survival, and core structure) carries a clear SIDM imprint as far back as $z\approx 15$. How that translates into observational constraints and signatures is an open question. 

\subsection*{Software Acknowledgment}
This work made use of the following software packages: \texttt{astropy} \citep{astropy:2013,astropy:2018,astropy:2022}, \texttt{Jupyter} \citep{2007CSE.....9c..21P,kluyver2016jupyter}, \texttt{matplotlib} \citep{Hunter:2007}, \texttt{numpy} \citep{numpy}, \texttt{pandas} \citep{mckinney-proc-scipy-2010}, \texttt{python} \citep{python}, \texttt{scipy} \citep{2020SciPy-NMeth}, \texttt{Colossus} \citep{Diemer2018colossus}, and \texttt{yt} \citep{2011ApJS..192....9T}.

Software citation information aggregated using \texttt{\href{https://www.tomwagg.com/software-citation-station/}{The Software Citation Station}} \citep{software-citation-station-paper,software-citation-station-zenodo}.

\begin{acknowledgments}
TBS acknowledges support from the National Science Foundation Graduate Research Fellowship Program under Grant No. 1839285. 
MS was supported by a research grant (VIL53081) from VILLUM FONDEN. 
MK acknowledges support from National Science Foundation Grant No. 2514888. 
This work used Stampede3 at Texas Advanced Computing Center through allocation PHY240306 from the Advanced Cyberinfrastructure Coordination Ecosystem: Services \& Support (ACCESS) program \citep{Boerner:2023}.
Large language models (LLMs) were used in the development of the analysis code, including to help generate figures, debug error messages, streamline code, add comments, and tidy scripts. LLMs were also used during manuscript revision as a proofreading aid, to check for grammatical errors, rephrase sentences, flag redundancy, and suggest improvements in clarity and language. TBS carefully reviewed all LLM output and takes full responsibility for the code and text. All scientific conclusions are the authors' own.
\end{acknowledgments}

\bibliography{mybib}
\bibliographystyle{aasjournal}

\appendix
\twocolumngrid

\section{Subhalo Suppression versus Host Mass at Other Redshifts}
\label{app:nsub-mass}

\begin{figure*}[t!]
    \centering
    \includegraphics[width=0.3\linewidth]{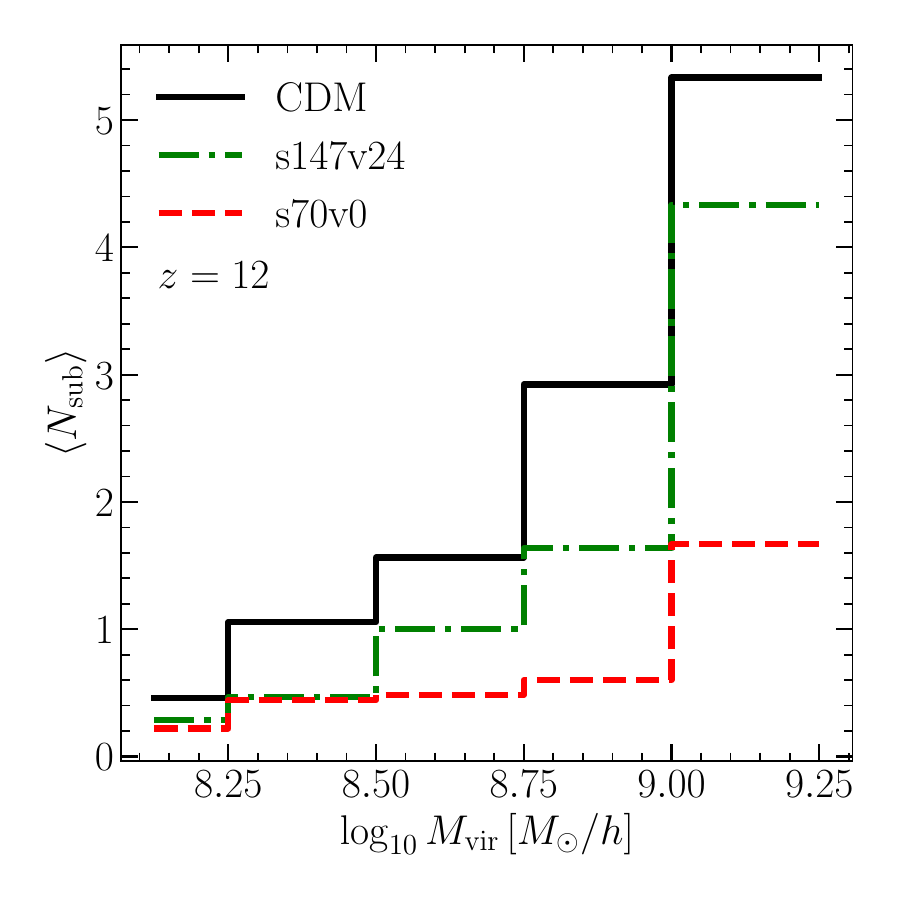}
    \includegraphics[width=0.3\linewidth]{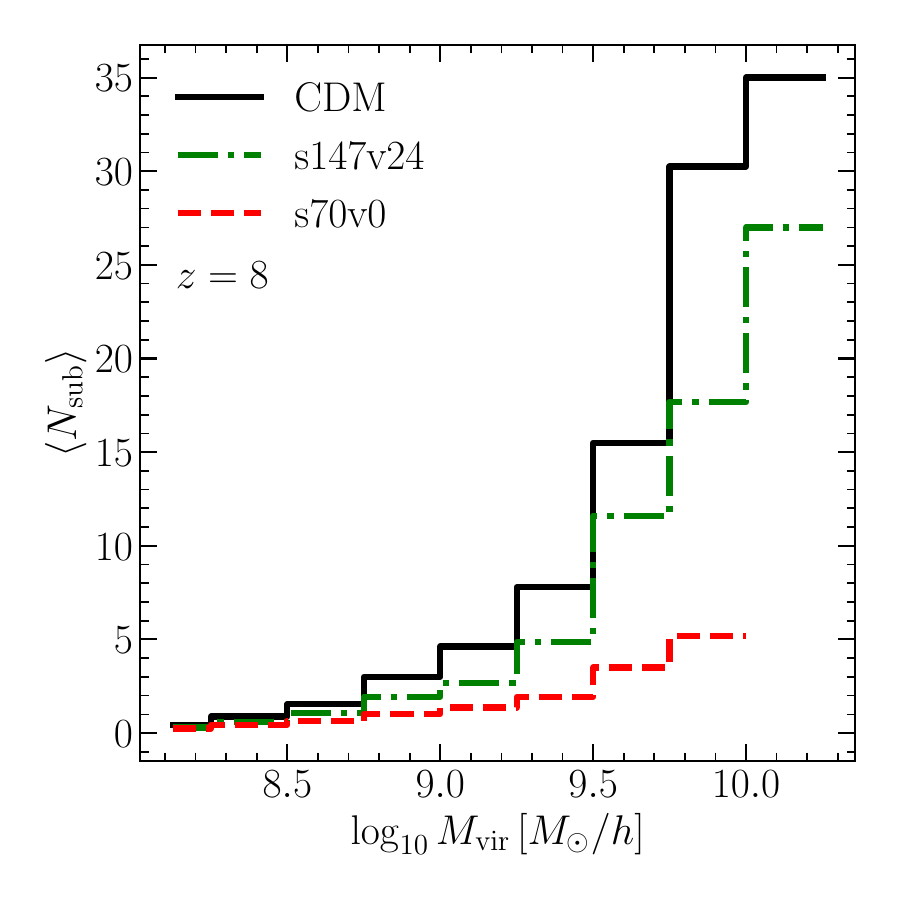}
    \includegraphics[width=0.3\linewidth]{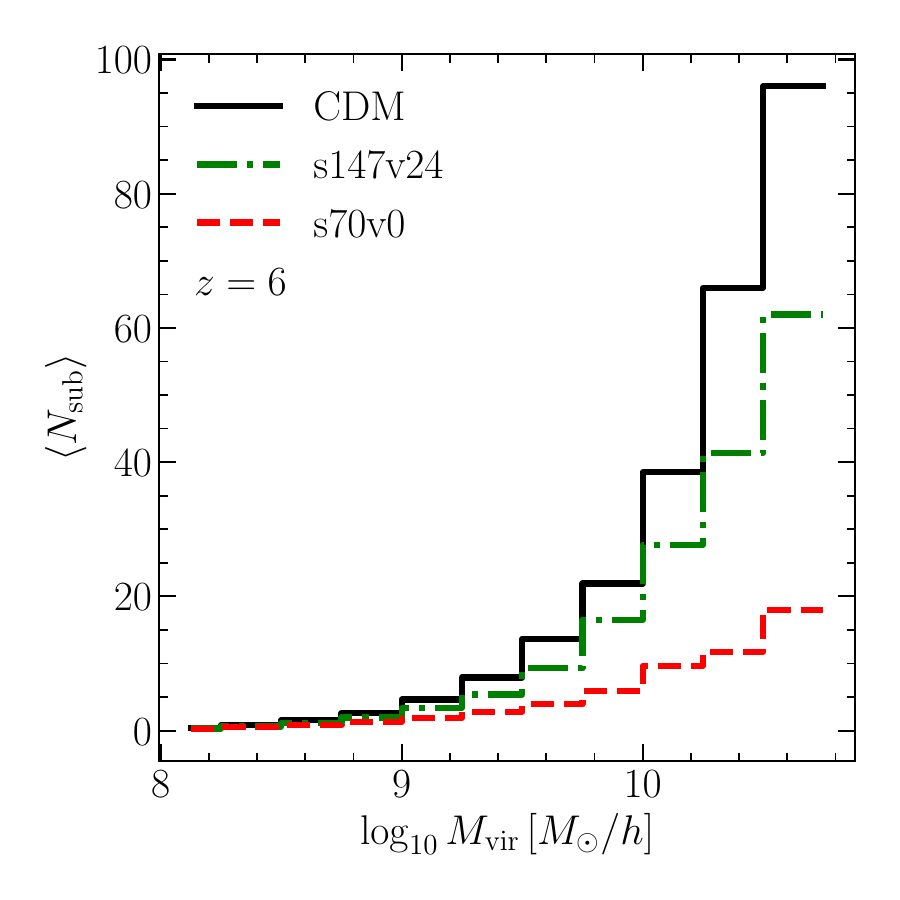}
    \caption{As Figure~\ref{fig:nsub-vs-mass}, but at $z=12$, 8, and 6 (left to right): average number of surviving subhalos per host, $\langle N_\mathrm{sub}\rangle$, as a function of host mass for CDM (black, solid), $\sigma/m = 70\,\mathrm{cm^2/g}$ (red, dashed), and $\sigma/m=147\,\mathrm{cm^2/g}$, $w=24\,\mathrm{km\,s^{-1}}$ (green, dot-dashed). Hosts are binned by their mass at the redshift shown. The suppression of surviving subhalos in SIDM grows with host mass at all redshifts, with CDM hosts having $\sim$3--6 times as many subhalos as s70v0 hosts in the highest-mass bins in which all three models have hosts.}
    \label{fig:nsub-vs-mass-appendix}
\end{figure*}

Figure~\ref{fig:nsub-vs-mass-appendix} shows the average number of surviving subhalos per host, $\langle N_{\rm sub}\rangle$, as a function of host mass at $z=12$, 8, and 6, in the same format as Figure~\ref{fig:nsub-vs-mass} ($z=10$). Hosts are binned by their mass at the redshift shown, in bins of 0.25\,dex (the lowest bin is narrower).

The ordering CDM~$>$~s147v24~$>$~s70v0 holds in every mass bin at every redshift, and the suppression grows with host mass, as at $z=10$. For $\sigma/m=70\,\mathrm{cm^2\,g^{-1}}$, CDM hosts have $\sim$2.1, 1.7, and 1.5 times as many subhalos as s70v0 hosts in the lowest-mass bin at $z=12$, 8, and 6, respectively, and $\sim$3.2, 5.9, and 5.3 times as many in the highest-mass bin in which all three models have hosts (corresponding to suppressions of $\sim$69\%, 83\%, and 81\%). The velocity-dependent model is suppressed by $\sim$20--40\% in the highest-mass bins. Because the most massive hosts grow with time, the highest bin probes different masses at different redshifts ($\log_{10}M_{\rm vir}/({\rm M_\odot}/\rm h)\approx9.0$--9.25, 9.75--10.0, and 10.5--10.75 at $z=12$, 8, and 6). Comparing the same host-mass bins at different redshifts, the suppression at fixed host mass does not grow with time. For hosts with $9.0\leq\log_{10}(M_{\rm vir}/{\rm M_\odot}\rm /h)<9.25$, CDM hosts have $\sim$3.2 times as many subhalos as s70v0 hosts at $z=12$ and $\sim$3.4 times as many at $z=8$, but only $\sim$2.5 times as many at $z=6$; for $9.75\leq\log_{10}(M_{\rm vir}/{\rm M_\odot}\,h^{-1})<10.0$, the factor decreases from $\sim$5.9 at $z=8$ to $\sim$3.7 at $z=6$. The increase of the suppression in the most massive hosts with time therefore largely reflects the growth of the host mass itself. 

In the lowest-mass bins $\langle N_{\rm sub}\rangle\lesssim0.5$, so the ratios there are uncertain. At $z=12$ the trend is also less clean: the CDM-to-s70v0 ratio rises from $\sim$2.1 to $\sim$4.9 over the first four bins and then falls to $\sim$3.2 in the highest bin, where $\langle N_{\rm sub}\rangle\lesssim5$ and the number of hosts is small, so Poisson noise is substantial. At $z=8$ there are no s70v0 hosts in the highest CDM mass bin.

\section{Searching for Core Collapse Along Main Branches}
\label{app:collapse_search}

To test whether any halos begin gravothermal collapse by $z=6$, we follow the most massive halos at $z=6$ in s70v0 and s147v24 back through time along their main branch, defined by the most-massive-progenitor flag in Consistent Trees. We restrict the sample to halos resolved with at least $5\times10^{4}$ particles at $z=6$, which leaves 268 halos in s70v0 and 265 in s147v24 ($1.4\times10^{9} \lesssim M_{\rm vir}/(M_\odot h^{-1}) \lesssim 3.7\times10^{10}$). At each snapshot between $z=15$ and $z=6$ we measure a central density $\rho_{\rm c}$, defined as the mean DM density inside the sphere enclosing the 200 innermost particles.

A halo that cores and begins collapsing should show a minimum in $\rho_{\rm c}$ followed by a sustained rise. We therefore locate the minimum of $\rho_{\rm c}$ at $z \le 12$, which gives each halo time to form a core, and flag the halo if $\rho_{\rm c}$ at any later snapshot exceeds this minimum by a factor of 3. This criterion flags 39 of 268 halos in s70v0 and 25 of 265 in s147v24.

The flagged halos do not show collapse. Nearly all are single-snapshot dips, with $\rho_{\rm c}$ higher at the snapshots before and after by a median factor of $\sim15$, and each falls on a snapshot where the main branch has just undergone a major merger, with $M_{\rm vir}$ growing by a median factor of $\sim3$ since the previous output. During a merger the density peak is poorly defined, so the halo center is ill-determined and $\rho_{\rm c}$ is underestimated.

We remove these cases by requiring that the minimum be preceded by a profiled snapshot with $\rho_{\rm c}$ within a factor of 2 of the minimum, and that neither the minimum nor the subsequent peak coincide with a major merger ($M_{\rm vir}$ growing by more than a factor of 3 in one output). After these cuts no halo rises by a factor of 3. Two halos pass the dip criterion alone. In one, the rise coincides with a factor of 12 increase in $M_{\rm vir}$ between $z=12$ and $z=11$, after which $\rho_{\rm c}$ declines steadily to $z=6$. In the other, the rise coincides with a factor of 2.2 increase between $z=8$ and $z=7$, the velocity dispersion increases at all radii from $0.1$ to $2\,{\rm kpc}$ rather than only in the center, and by $z=6$ the central density has returned to its earlier value. In both, the inner velocity dispersion never exceeds the outer value, so neither shows the central temperature inversion expected from gravothermal collapse.

We conclude that none of the halos tracked here shows evidence of core collapse by $z=6$. This agrees with the merger-driven picture in Section~\ref{sec:mergers}: the halos are repeatedly heated by major mergers on timescales shorter than those required for collapse. Snapshot spacing of $\sim 20$--$170\,{\rm Myr}$ could miss short-lived features. Finally, because the halos grow rapidly, the particle cut at $z=6$ does not guarantee the same resolution at earlier times: at the snapshot of minimum central density the halos contain a median of $\sim 6\times10^{4}$ particles and as few as $\sim 5\times10^{3}$, well below the $\sim10^{6}$ needed for converged collapse timing \citep{Palubski:2024, Mace:2024}.

\section{Effective and Merger-Scale Cross Sections}
\label{app:sigma-eff}

\begin{figure}
    \centering
    \includegraphics[width=0.84\linewidth]{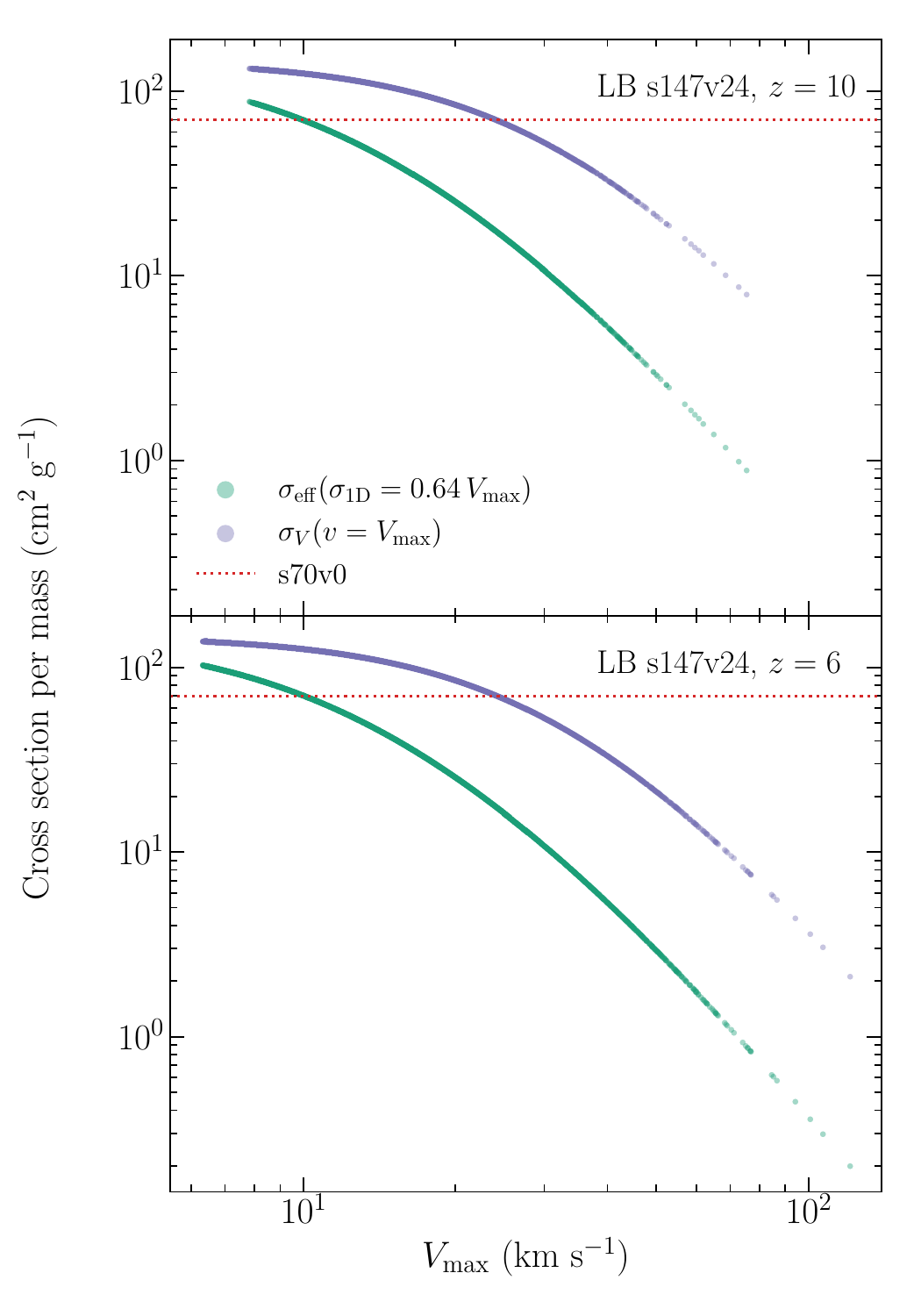}
    \caption{Cross sections of the s147v24 model for \texttt{LB} host halos above our 200-particle resolution limit at $z=10$ (top) and $z=6$ (bottom), as a function of $V_{\rm max}$. Green points show the effective cross section $\sigma_{\rm eff}$ (Eq.~4.2 of \citealt{Yang:2022hkm}) at $\sigma_{\rm 1D}=0.64\,V_{\rm max}$ and purple points show the viscosity cross section at $v=V_{\rm max}$. The dotted line marks the s70v0 cross section, $70~\rm cm^2/g$, for comparison.}
    \label{fig:sigma-vmax}
\end{figure}

The s147v24 model is specified by the viscosity cross section $\sigma_{\scriptscriptstyle V}(v)$, but how strongly self-interactions act in a given process depends on which relative velocities dominate it. We characterize the model with two quantities, shown in Figure~\ref{fig:sigma-vmax} for the \texttt{LB} s147v24 host halos at $z=10$ and $z=6$. The first is the effective cross section $\sigma_{\rm eff}$ (Eq.~4.2 of \citealt{Yang:2022hkm}), the average of $\sigma_{\scriptscriptstyle V}$ over a Maxwellian distribution of one-dimensional dispersion $\sigma_{\rm 1D}$, weighted by $v^5\sin^2\theta$. It sets the rate of heat conduction within a halo, and therefore governs core formation and gravothermal evolution; for subhalos, the resulting cores also make them easier to strip tidally. The second is $\sigma_{\scriptscriptstyle V}$ evaluated at $v=V_{\rm max}$. Particles of an infalling subhalo meet those of its host at relative velocities comparable to the host's orbital velocity, $\sim V_{\rm max}$, so this quantity sets the rate of evaporation and the heating deposited by mergers (Sections~\ref{sec:subhalo-survival} and~\ref{sec:mergers}). We express both as functions of $V_{\rm max}$, which sets both the internal dispersion and the infall velocity, so that the two can be compared on a single axis; for $\sigma_{\rm eff}$ we take $\sigma_{\rm 1D}=0.64\,V_{\rm max}$, the mapping used for the collapse prescription (Section~\ref{sec:analytic_collapse}).

Because both quantities depend on $V_{\rm max}$ alone, the halos lie on a single curve in each panel, and the figure shows where the host population sits along it. The effective cross section exceeds the s70v0 value of $70~\rm cm^2/g$ only for $V_{\rm max}\lesssim10~\rm km/s$, while $\sigma_{\scriptscriptstyle V}(V_{\rm max})$ exceeds it for $V_{\rm max}\lesssim24~\rm km/s$. For the 100 most massive hosts at $z=6$ ($V_{\rm max}\approx49$--121~km/s), $\sigma_{\rm eff}\approx0.2$--3~$\rm cm^2/g$ and $\sigma_{\scriptscriptstyle V}(V_{\rm max})\approx2$--22~$\rm cm^2/g$, and at $z=10$ ($V_{\rm max}\approx35$--75~km/s) the corresponding ranges are $\approx0.9$--7 and 8--41~$\rm cm^2/g$. In these hosts the s147v24 model is therefore weaker than s70v0 both within halos and in host--subhalo scattering, by a factor of $\gtrsim2$ in $\sigma_{\scriptscriptstyle V}(V_{\rm max})$ and an order of magnitude or more in $\sigma_{\rm eff}$, consistent with its intermediate subhalo suppression and halo shapes.

\end{document}